\documentclass[amsmath,amssymb,aps,prl,reprint,
floatfix,superscriptaddress,longbibliography]{revtex4-2}

\usepackage[english]{babel}
\usepackage[T1]{fontenc}
\usepackage{graphicx}
\usepackage{xcolor}
\usepackage{circledsteps}
\usepackage{physics}
\usepackage{units}
\usepackage{epsfig}
\usepackage{psfrag}
\usepackage{tikz}
\usepackage{revsymb}
\usepackage{comment}
\usepackage[version=4]{mhchem}
\usepackage{lipsum}
\definecolor{linkscolor}{RGB}{10,55,130}

\usepackage[
    colorlinks=true,
    linkcolor=linkscolor,
    citecolor=linkscolor,
    urlcolor=linkscolor,
    breaklinks=true
]{hyperref}

\begin{document}

\title{Universal Scaling Theory of Resonant Energy Transfer in Optical Cavities}

\author{Kunmin Wu}
\affiliation{Université de Strasbourg, CNRS, Institut de Physique et Chimie des Matériaux de Strasbourg, UMR 7504, F-67000 Strasbourg, France}
\author{Eliana Fiorelli}
\affiliation{Université de Strasbourg, CNRS, Institut de Physique et Chimie des Matériaux de Strasbourg, UMR 7504, F-67000 Strasbourg, France}
\author{David Hagenmüller}
\email{david.hagenmuller@ipcms.unistra.fr}
\affiliation{Université de Strasbourg, CNRS, Institut de Physique et Chimie des Matériaux de Strasbourg, UMR 7504, F-67000 Strasbourg, France}
\author{R\'{e}mi Avriller}
\email{remi.avriller@ipcms.unistra.fr}
\affiliation{Université de Strasbourg, CNRS, Institut de Physique et Chimie des Matériaux de Strasbourg, UMR 7504, F-67000 Strasbourg, France}

\begin{abstract}
We develop a unified theory of resonant energy transfer (RET) between individual molecules in a lossless optical cavity, revealing a hierarchy of emergent length scales associated with cavity-mode cutoffs. These scales govern the crossover between quasi-two-dimensional electrostatic, evanescent, and propagating dipole--dipole interactions. Near each cutoff, the characteristic length diverges as the in-plane group velocity vanishes, leading to extended logarithmic interactions and enhanced RET. At large intermolecular separations $\rho$, the cavity confinement changes the free-space transfer-rate scaling from $\rho^{-2}$ to $\rho^{-1}$, while interference between propagating modes produces oscillations. Our results highlight how electromagnetic confinement reshapes intermolecular interactions independently of collective strong light--matter coupling, with potential implications for other cavity-modified molecular processes.
\end{abstract}

\date{\today}

\maketitle

Resonant energy transfer (RET) plays a central role in physics, chemistry, and biology~\cite{Jones2019,Wu1994,Chenu2015}. This process involves the transfer of electronic excitation energy from a donor to an acceptor molecule, mediated by dipole--dipole interactions through the electromagnetic (EM) field~\cite{Book_Craig_Thiru}. In three-dimensional (3D) free space, a unified quantum electrodynamic theory of RET predicts a crossover~\cite{Daniels2003,Salam2018} between near-field F\"orster RET~\cite{Forster1948}, characterized by electrostatic interactions and a $\rho^{-6}$ transfer rate for intermolecular separations $\rho\ll\lambdabar_\Delta$, and retarded far-field RET, with a rate typically scaling as $\rho^{-2}$ for $\rho\gg\lambdabar_\Delta$. Here, $\lambdabar_\Delta=c/\Delta$ is the reduced transition wavelength, with $c$ the speed of light and $\Delta$ the molecular transition frequency.

Despite its success, the unified theory of RET in free space must be extended to account for structured EM environments, which can profoundly modify the spatial dependence of energy transfer~\cite{Dung2002}. The influence of photonic and plasmonic structures on near-field F\"orster RET has been extensively studied and debated~\cite{Andrews&Barnes2000,Blum2012,Ghenuche2014,Konrad2015,detorres2016,Wubs_2016,Cortes2018}, while their ability to mediate long-distance energy transfer has been demonstrated experimentally~\cite{Gotzinger2006,vanDiepen2025,Holman2026} and theoretically explored~\cite{deRoque_2015,Akulov2018,buendia2024long}.

These studies illustrate how EM engineering can modify RET, even in the weak light--matter coupling regime, where the donor and acceptor retain their individual character. By contrast, collective strong coupling occurs when coherent energy exchange between many molecules and a shared EM mode overcomes their losses~\cite{Kimble1998,Raimond2001}, leading to the formation of hybrid light--matter states known as polaritons~\cite{hopfield1958}. Experiments in Fabry--Perot cavities have demonstrated polariton-enhanced energy transfer~\cite{Coles2014,Ebbesen2016,Zhong2016,Zhong2017,Georgiou2021,Dovzhenko2021,Tibben2023,cargioli2024active,wu2025,sandik2025}, motivating theoretical studies~\cite{Schachenmayer2015,Feist2015,Du2018,SaezBlazquez2018,reitz2018energy,Schafer2019,Cao2022,Zhang2024}. However, most of these studies rely on a single, spatially homogeneous cavity mode, which cannot capture the spatial dependence of dipole--dipole interactions. Resolving this dependence requires a Fourier decomposition of the EM field, including far-detuned modes~\cite{Dherbecourt2026}, as considered in earlier multimode treatments~\cite{Basko2000,Basko2004}.

Disentangling the effects of cavity confinement from those of collective strong coupling requires a description of RET at the level of individual molecular pairs. Previous perturbative studies have established how cavity geometry, dipole orientation, and EM resonances modify RET~\cite{Kobayashi1995,Goldstein1997,Agarwal1998,LaCount2016,Rustomji2019,Wei2021}, but a systematic understanding of the spatial crossovers near successive cavity-mode cutoffs, namely in regions of the dispersion relation at vanishing in-plane wavevector, is still lacking.

In this Letter, we identify a hierarchy of emergent length scales governing RET between individual molecules in a planar Fabry--Perot cavity. These scales arise from the full dispersive cavity-mode structure and provide a unified analytical theory of the spatial crossovers between electrostatic, evanescent, and propagating interactions. In particular, they offer a transparent physical explanation for the resonant enhancement of RET near successive cavity-mode cutoffs, revealing how EM confinement alone can profoundly reshape intermolecular energy transfer without invoking collective strong light--matter coupling.

Beyond energy transfer, experiments in planar Fabry--Perot cavities have also revealed modifications of chemical reactivity~\cite{hutchison2012,Thomas2019}, charge transport~\cite{Kumar2024}, crystallization~\cite{hirai2021}, and intermolecular interactions~\cite{biswas2025}. An intriguing question is why some of these effects appear particularly sensitive to resonance between the relevant molecular excitation and a cavity mode at its cutoff, rather than at finite in-plane wavevectors~\cite{Ebbesen2016,Ying2024}. Our results reveal that the vanishing in-plane group velocity at cutoff gives rise to a large spatial length scale that governs RET and may also be relevant to other local molecular processes.

\begin{figure*}[t]
\centering
\includegraphics[width=0.99\textwidth]{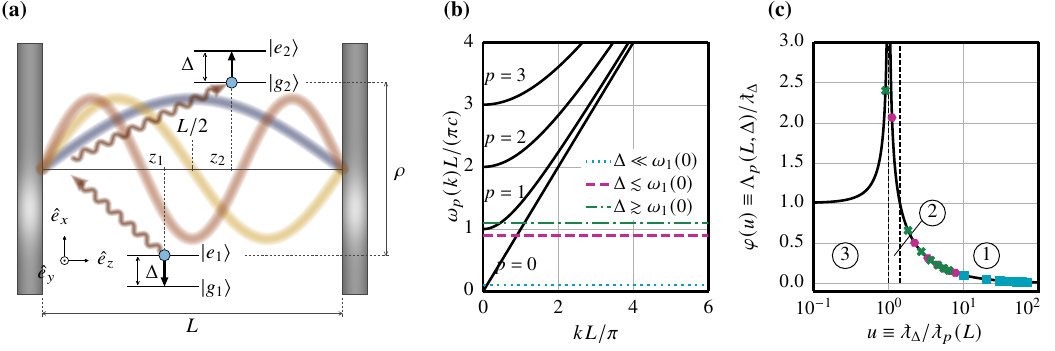}
\caption{\textbf{Cavity photon dispersion and emergent length scales.}
(a) Schematic of a Fabry--Perot cavity containing two molecular two-level systems undergoing resonant energy transfer mediated by virtual cavity photons.
(b) Normalized cavity photon frequency $\omega_p(k)L/(\pi c)$ versus normalized in-plane wavevector $kL/\pi$. Horizontal lines indicate three molecular transition frequencies: $\Delta=0.1\,\omega_1(0)$ (blue dotted), $\Delta=0.9\,\omega_1(0)$ (magenta dashed), and $\Delta=1.1\,\omega_1(0)$ (green dash-dotted).
(c) Universal function $\varphi(u)=\Lambda_p(L,\Delta)/\lambdabar_\Delta$ [Eq.~\eqref{Universal_function}] versus $u=\lambdabar_\Delta/\lambdabar_p(L)$ (solid black curve). Symbols indicate the first seven cavity modes for the three transition frequencies in (b), illustrating the quasi-two-dimensional electrostatic ($\Circled{1}$), evanescent ($\Circled{2}$), and propagating ($\Circled{3}$) regimes. Colors correspond to those in (b).
}

\label{fig:Fig1}
\end{figure*}

\textit{Model and emergent length scales}---We consider two identical molecules modeled as two-level systems with ground state $\ket{g}$, excited state $\ket{e}$, and transition frequency $\Delta$. The molecules are embedded in a planar cavity of length $L$ formed by two perfectly reflecting mirrors [Fig.~\ref{fig:Fig1}(a)]. Their positions are $\vec{R}_j=\vec{R}_{j,\parallel}+z_j\hat{e}_z$ ($j=1,2$), where $\vec{R}_{j,\parallel}$ and $z_j$ denote the in-plane and axial coordinates, respectively. They couple to the EM field through their electric transition dipoles $\vec{\mu}_j=\mu_j\hat{\mu}_j$, where $\mu_j$ is the magnitude and $\hat{\mu}_j$ the unit vector specifying the dipole orientation. Confinement along $z$ gives rise to discrete photon branches with dispersion $\omega_p(k)=c\sqrt{k^2+\lambdabar_p^{-2}(L)}$, where $k$ is the in-plane wavevector magnitude and $\lambdabar_p(L)=L/(p\pi)$ is the reduced wavelength of mode $p$. As shown in Fig.~\ref{fig:Fig1}(b), each branch $p>0$ has a cutoff frequency $\omega_p(0)=c/\lambdabar_p(L)$ at normal incidence ($k=0$). The in-plane group velocity $v_p(k)=\partial_k\omega_p(k)=c^2k/\omega_p(k)$ vanishes at the cutoff and approaches $c$ at large $k$, whereas the $p=0$ branch has a constant group velocity $c$.

Since RET is mediated by the cavity EM field, its spatial dependence is governed by the cavity modes sampled at the molecular transition frequency $\Delta$. For each cavity mode $p$, the resonance condition $\omega_p(k_p)=\Delta$, analytically continued to complex wavevectors below the cutoff, yields $k_p^2=\lambdabar_\Delta^{-2}-\lambdabar_p^{-2}(L)$. Above the cutoff [$\Delta>\omega_p(0)$], $k_p$ is real and the field propagates in the plane with an oscillation length $1/k_p=c\lambdabar_\Delta/v_p(k_p)$, which diverges as the group velocity vanishes. Conversely, below the cutoff [$\Delta<\omega_p(0)$], $k_p$ becomes imaginary, leading to an evanescent field with decay length $1/|k_p|$. In both cases, the spatial response is governed by an emergent in-plane length scale $\Lambda_p(L,\Delta)=1/|k_p|=\lambdabar_\Delta\varphi[\lambdabar_\Delta/\lambdabar_p(L)]$, where
\begin{equation}
\varphi(u)=\frac{1}{\sqrt{|1-u^2|}}\,.
\label{Universal_function}
\end{equation}
The universal function $\varphi(u)$ reveals three regimes determined by $u=\lambdabar_\Delta/\lambdabar_p(L)=\omega_p(0)/\Delta$ for each mode $p$, as shown in Fig.~\ref{fig:Fig1}(c). In regime $\Circled{1}$ ($u>\sqrt{2}$), the mode is evanescent with $\Lambda_p<\lambdabar_\Delta$. Far below the cutoff, where $\Delta\ll\omega_p(0)$ for all $p>0$ [blue dotted line in Fig.~\ref{fig:Fig1}(b)], the emergent length reduces to $\Lambda_p\simeq\lambdabar_p(L) \ll \lambdabar_\Delta$, recovering the length scale imposed by the cavity boundaries. As shown below, the contribution of these evanescent modes recovers the quasi-two-dimensional (quasi-2D) electrostatic limit. In regime $\Circled{2}$ ($1<u<\sqrt{2}$), the mode remains evanescent, but its decay length exceeds the molecular transition wavelength, $\Lambda_p>\lambdabar_\Delta$, as illustrated for $p=1$ just below the cutoff [magenta dashed line in Fig.~\ref{fig:Fig1}(b)]. Finally, in regime $\Circled{3}$ ($0\leq u<1$), the mode becomes propagating, with $\Lambda_p=n_p\lambdabar_\Delta$, where $n_p=c/v_p(k_p)>1$ is the effective group index, reflecting slow-light propagation [green dash-dotted line in Fig.~\ref{fig:Fig1}(b)]. Approaching the cutoff from either side, the emergent length diverges as $\Lambda_p\simeq\lambdabar_\Delta/\sqrt{2|1-\lambdabar_\Delta/\lambdabar_p(L)|}$, allowing cavity-mediated interactions to extend over distances much larger than both the molecular transition wavelength and the cavity length scale.

\emph{Cavity-mediated dipole-dipole interaction}---We now show how the emergent length scales identified above govern the retarded dipole--dipole interaction responsible for RET. Starting from the dipole-gauge Hamiltonian, which consistently accounts for the conducting boundaries and their image-dipole contributions~\cite{QED_In_Cavity}, we derive the effective interaction to second order in the light--matter coupling between the two configurations in which one molecule is in its excited state $\ket{e}$ and the other is in its ground state $\ket{g}$. The interaction reads
$V(z_1,z_2,\vec{\rho})=
\hat{\mu}_1\cdot\overleftrightarrow{V}(z_1,z_2,\vec{\rho})\cdot\hat{\mu}_2$, where $\overleftrightarrow{V}$ is the interaction tensor and $\vec{\rho}=\vec{R}_{2,\parallel}-\vec{R}_{1,\parallel}$ is the in-plane intermolecular separation vector. The calculation involves summing over virtual photon processes and cavity modes, with the appropriate integration contour fixed by the time ordering of the perturbative expansion~\cite{Daniels2003,Note1}. For the in-plane components of the interaction tensor, $V_{\alpha\beta}=\hat{e}_\alpha\cdot \overleftrightarrow{V}\cdot\hat{e}_\beta$
($\alpha,\beta=x,y$), introducing $\tilde{\rho}_p=\rho/\Lambda_p(L,\Delta)$ and $\rho_\alpha=\hat{\rho}\cdot\hat{e}_\alpha$, with $\hat{\rho}=\vec{\rho}/\rho$, we obtain
\begin{align}
V_{\alpha\beta}(z_1,z_2,\vec{\rho})
&=V_0\sum_{p=1}^{\infty}
\sin\left(\frac{z_1}{\lambdabar_p}\right)
\sin\left(\frac{z_2}{\lambdabar_p}\right)
\nonumber\\
&\quad\times\left[
f_p(\tilde{\rho}_p)\delta_{\alpha\beta}
+g_p(\tilde{\rho}_p)\rho_\alpha \rho_{\beta}
\right],
\label{Potential_dd}
\end{align}
where $V_0=\mu_1\mu_2/(4\pi\varepsilon_0\lambdabar_\Delta^3)$
sets the characteristic dipole--dipole interaction energy.
The sine profiles encode confinement along the cavity axis, with the characteristic length scale $\lambdabar_p(L)$, while translational and rotational invariance in the plane constrain the transverse tensor structure to the two terms in brackets. The dimensionless functions $f_p$ and $g_p$ describe the radial dependence of the two in-plane tensor contributions~\cite{Note1}. Crucially, both functions are governed by the same mode-dependent length scale $\Lambda_p(L,\Delta)$ introduced in Eq.~\eqref{Universal_function}, irrespective of whether the corresponding cavity mode is evanescent or propagating. Thus, this length scale directly determines the spatial range of the intermolecular interaction. This structure extends to arbitrary dipole orientations, with out-of-plane components additionally coupling to the fundamental $p=0$ mode~\cite{Note1}.

\begin{figure}[t]
\centering
\includegraphics[width=0.99\linewidth]{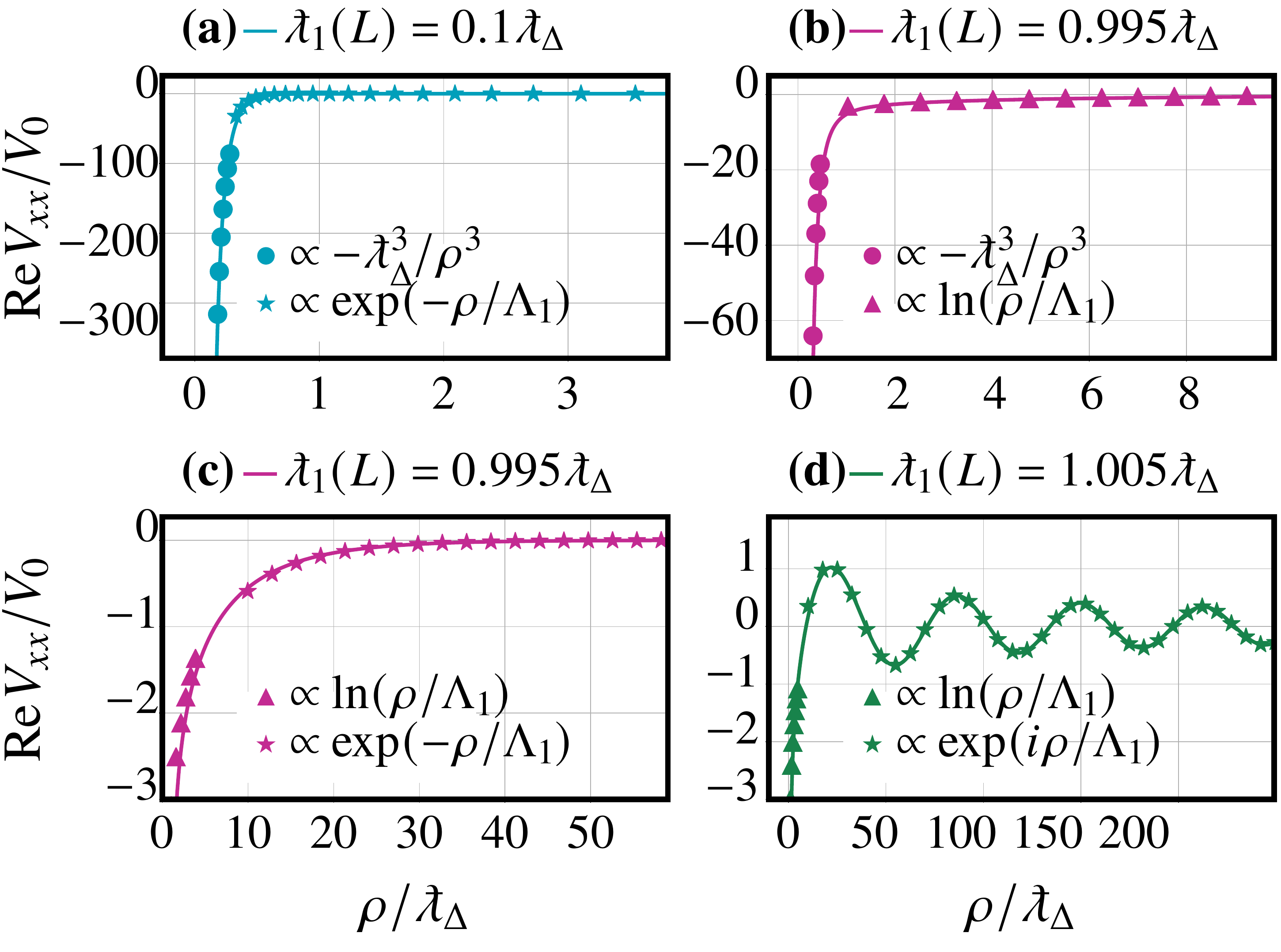}
\caption{\textbf{Cavity-mediated dipole--dipole interaction.} Real part of the dipole--dipole interaction, $\operatorname{Re} V_{xx}/V_0$, versus intermolecular separation $\rho/\lambdabar_\Delta$ for two $x$-oriented dipoles at the cavity midplane ($z_1=z_2=L/2$). Solid curves show the numerical evaluation of Eq.~\eqref{Potential_dd}. The colors denote the three regimes of Fig.~\ref{fig:Fig1}(b), and the symbols show their asymptotic forms. (a) Quasi-2D electrostatic regime (blue), $\lambdabar_1(L)=0.1\lambdabar_\Delta$. Circles and stars correspond to Eqs.~\eqref{Regime_q2D_1a} and~\eqref{Regime_q2D_1b}, respectively. (b,c) Evanescent regime (magenta), $\lambdabar_1(L)=0.995\lambdabar_\Delta$, shown over two distance ranges. Circles, triangles, and stars correspond to Eqs.~\eqref{Regime_q2D_1a}, \eqref{Regime_2a}, and~\eqref{Regime_2b}, respectively. (d) Propagating regime (green), $\lambdabar_1(L)=1.005\lambdabar_\Delta$. Triangles and stars correspond to Eqs.~\eqref{Regime_2a} and~\eqref{Regime_1_1}, respectively. All panels show $\rho>\lambdabar_c=d_c/\pi$, where $d_c$ is the minimum separation for negligible wave-function overlap and validity of the dipole approximation.}
\label{fig:Fig2}
\end{figure}

To illustrate these results, we consider two molecules in the cavity midplane, $z_1=z_2=L/2$, with transition dipoles aligned along their in-plane separation, $\hat{\mu}_1=\hat{\mu}_2=\hat{e}_x$ and $\vec{\rho}=\rho\hat{e}_x$. In this configuration, the interaction reduces to $V_{xx}(\rho)$, whose real part is shown in Fig.~2. Here, we fix the molecular transition frequency $\Delta$ and vary the cavity length $L$ across the first mode cutoff, as illustrated in Fig.~\ref{fig:Fig1}(b). We first consider the off-resonant regime $\Circled{1}$, where $\Delta=0.1\,\omega_1(0)$, corresponding to $\lambdabar_1(L)=0.1\lambdabar_\Delta$. All modes $p\geq 1$ are evanescent, whereas the propagating mode $p=0$ does not couple to in-plane dipoles. The interaction then reduces to the classical quasi-2D electrostatic interaction between conducting plates~\cite{Note1}, with two limiting behaviors:
\begin{eqnarray}
\frac{V^{\Circled{1}}_{xx}(\rho\ll L)}{V_0}
&\approx&
-2\left(\frac{\lambdabar_\Delta}{\rho}\right)^3
\label{Regime_q2D_1a}\, ,\\
\frac{V^{\Circled{1}}_{xx}(\rho\gg L)}{V_0}
&\approx&
-4\left(\frac{\lambdabar_\Delta}{\lambdabar_1}\right)^3
\mathcal{F}_{\rm ev}\left(\frac{\rho}{\lambdabar_1}\right)
\label{Regime_q2D_1b}\, ,
\end{eqnarray}
where $\mathcal{F}_{\rm ev}(x)=e^{-x}/\sqrt{2\pi x}$. At short distances [Eq.~\eqref{Regime_q2D_1a}], many evanescent modes contribute, recovering the familiar $1/\rho^3$ (near-field) dipole--dipole interaction in 3D free space [blue points in Fig.~\ref{fig:Fig2}(a)]. At large distances [Eq.~\eqref{Regime_q2D_1b}], the interaction is instead dominated by the first evanescent mode $p=1$, leading to exponential screening over the characteristic length $\Lambda_1(L,\Delta)\approx\lambdabar_1(L)$ imposed by the conducting mirrors [blue stars]. As the cavity approaches the first cutoff from below, the $p=1$ mode remains evanescent but acquires a much larger decay length $\Lambda_1\gg\lambdabar_\Delta$, while higher-order modes remain strongly confined, namely $\Lambda_p \sim \lambdabar_{p} < \lambdabar_\Delta$ ($p\geq 2$). This corresponds to regime $\Circled{2}$, illustrated in Figs.~\ref{fig:Fig2}(b)--(c) for $\lambdabar_1(L)=0.995\lambdabar_\Delta$. Although the short-distance interaction still recovers Eq.~\eqref{Regime_q2D_1a}, the separation of scales $\Lambda_1\gg\lambdabar_\Delta$ gives rise to an extended intermediate regime dominated by the nearly resonant $p=1$ mode:
\begin{eqnarray}
\frac{V^{\Circled{2}}_{xx}(\lambdabar_\Delta\ll\rho\ll\Lambda_1)}{V_0}
&\approx&
\frac{4}{\pi} \left[\gamma + \ln\left(\frac{\rho}{2\Lambda_1}\right) \right]
\label{Regime_2a}\, ,\\
\frac{V^{\Circled{2}}_{xx}(\rho\gg\Lambda_1)}{V_0}
&\approx&
-4\, \mathcal{F}_{\rm ev}\left(\frac{\rho}{\Lambda_1}\right)
\label{Regime_2b}\, ,
\end{eqnarray}
where $\gamma$ is the Euler--Mascheroni constant. Remarkably, the interaction now exhibits a logarithmic dependence on $\rho$ over the intermediate range $\lambdabar_\Delta\ll\rho\ll\Lambda_1$ [magenta triangles, Eq.~\eqref{Regime_2a}], reminiscent of 2D electrostatics. This behavior originates from the nearly resonant evanescent mode rather than from the classical electrostatic limit. At larger distances $\rho\gg\Lambda_1$, exponential screening is recovered [magenta stars, Eq.~\eqref{Regime_2b}], as in regime $\Circled{1}$, but with a strongly enhanced decay length $\Lambda_1\gg\lambdabar_1(L)$. Finally, crossing the cutoff turns the $p=1$ mode from evanescent to propagating, as in the regime $\Circled{3}$ [green curve in Fig.~\ref{fig:Fig2}(d)], for $\lambdabar_1(L)=1.005\lambdabar_\Delta$. Close to the cutoff, the mode has a small in-plane group velocity and a large characteristic length $\Lambda_1\gg\lambdabar_\Delta$. The short-distance and intermediate logarithmic behaviors remain analogous to those of the regime $\Circled{2}$. The qualitative change occurs at $\rho\gg\Lambda_1$, where the interaction becomes oscillatory rather than exponentially suppressed:
\begin{eqnarray}
\frac{V^{\Circled{3}}_{xx}(\rho)}{V_0}
&\approx&
-4\, \mathcal{F}_{\rm pr}\left(\frac{\rho}{\Lambda_1}\right)
\label{Regime_1_1}\, ,
\end{eqnarray}
with $\mathcal{F}_{\rm pr}(x)=e^{{\rm i}(x+\pi/4)}/\sqrt{2\pi x}$. The complex-valued interaction reflects the continuum of propagating in-plane wavevectors supported by the $p=1$ cavity branch, giving rise to both dispersive (real) and dissipative (imaginary) contributions. The full complex potential also recovers the free-space result when the cavity confinement becomes negligible ($L\to \infty$)~\cite{Note1}.

\emph{Cavity-modified resonant energy transfer}---We now examine how the cavity-modified dipole--dipole interaction affects RET, focusing on its EM contribution and neglecting vibrational relaxation~\cite{Du2018,Cao2022} and possible non-Markovian effects arising from electronic--vibrational coupling~\cite{Arnardottir2025}. The orientationally averaged RET rate is proportional to~\cite{3D_Rotational_Averaging,Note1}
\begin{align}
\left\langle |V(z_1,z_2,\vec{\rho})|^2 \right\rangle
&= \frac{1}{9}\operatorname{Tr}\!\left[
\overleftrightarrow{V}\overleftrightarrow{V}^{\dagger}
\right]
\equiv \frac{V_0^2}{9}W,
\label{Rate_RET_1}
\end{align}
where $\langle\cdots\rangle$ denotes the average over the orientations of the two molecular transition dipoles, assumed to be independently and isotropically distributed. The dimensionless quantity $W$ characterizes the cavity-modified RET rate. Importantly, the orientational average probes all components of the interaction tensor, including the out-of-plane component $V_{zz}=\hat{e}_{z}\cdot \overleftrightarrow{V}\cdot\hat{e}_{z}$, which couples to the fundamental propagating mode $p=0$~\cite{Note1}. We again focus on the case of molecules located at the cavity midplane, $z_1=z_2=L/2$, where the interaction tensor is diagonal, $\overleftrightarrow{V}=\mathrm{diag}(V_{xx},V_{yy},V_{zz})$, and $W=\sum_{a=x,y,z}|V_{aa}|^2/V_0^2$.

\begin{figure}[t]
\centering
\includegraphics[width=0.99\linewidth]{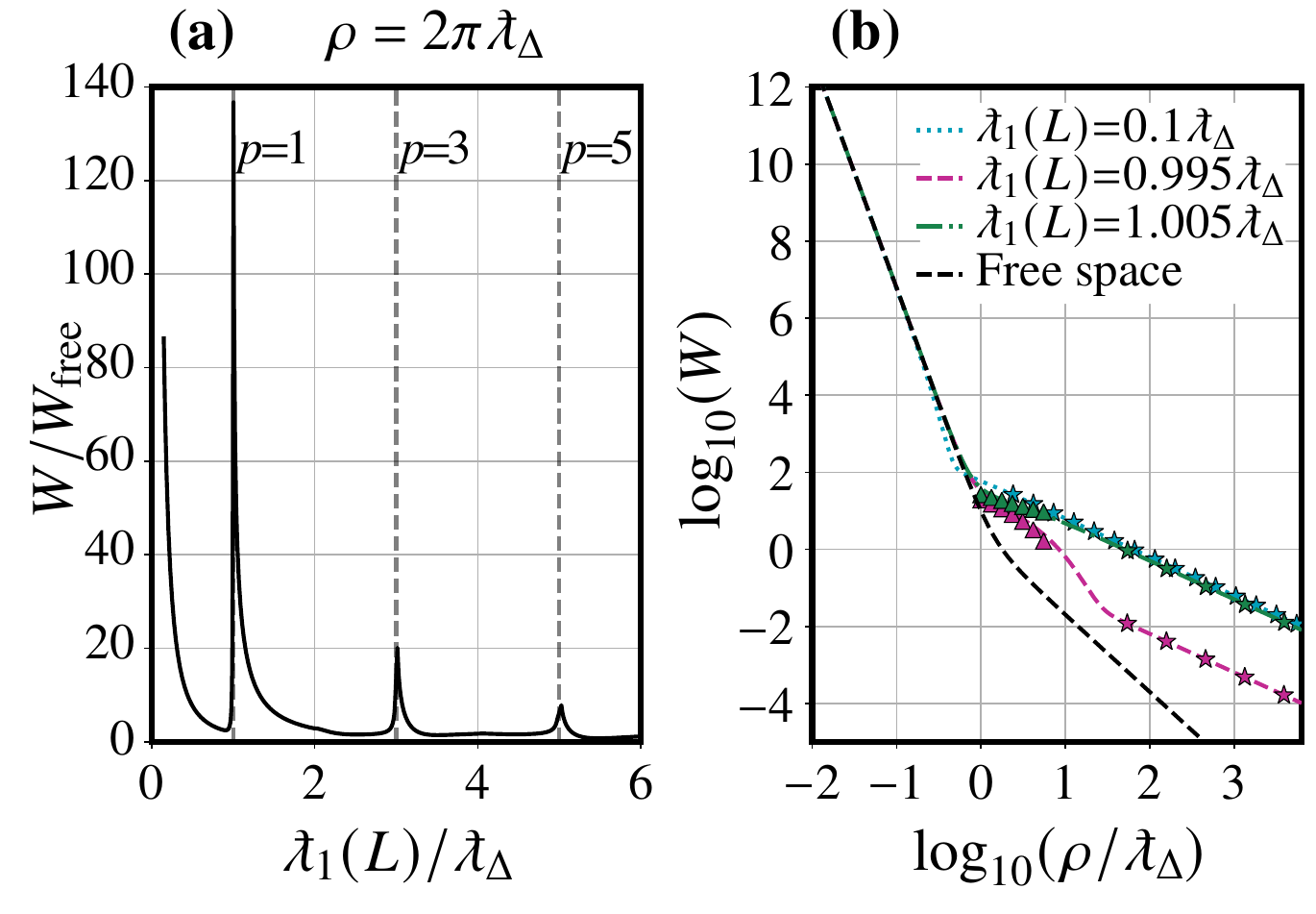}
\caption{\textbf{Resonance energy transfer in a planar cavity.}
(a) Normalized RET rate $W/W_{\rm free}$ as a function of $\lambdabar_1(L)/\lambdabar_\Delta$ at $\rho=2\pi\lambdabar_\Delta$. The solid black curve is obtained from Eq.~\eqref{Rate_RET_1}. Vertical dashed lines mark the cutoffs of the odd cavity modes $p=1,3,5$. (b) RET rate $W$ as a function of intermolecular distance $\rho/\lambdabar_\Delta$ on logarithmic scales. The dotted cyan, dashed magenta, and dash-dotted green curves correspond to $\lambdabar_1(L)/\lambdabar_\Delta=0.1$, $0.995$, and $1.005$, respectively. Cyan and magenta stars show the asymptote of Eq.~\eqref{Rate_Regime_q2D_1b}. Magenta and green triangles show the asymptotes of Eqs.~\eqref{Rate_Regime_2a} and~\eqref{Rate_Regime_3a}, respectively, and green stars show that of Eq.~\eqref{Rate_Regime_3b}. The dashed black curve gives the free-space rate.}
\label{fig:Fig3}
\end{figure}

Figure~\ref{fig:Fig3}(a) shows the normalized RET rate $W/W_{\rm free}$ as a function of the cavity length $\lambdabar_1(L)/\lambdabar_\Delta$, at fixed intermolecular separation $\rho=2\pi\lambdabar_\Delta$. Here, $W_{\rm free}=6(\lambdabar_\Delta/\rho)^6+2(\lambdabar_\Delta/\rho)^4+2(\lambdabar_\Delta/\rho)^2$
is the corresponding free-space result. Pronounced enhancements occur near the successive cavity-mode cutoffs $\Delta\simeq\omega_p(0)$, reflecting the strong increase of the emergent length $\Lambda_p$. At the cavity midplane, the resonances are particularly pronounced for odd modes, while even modes couple only to out-of-plane dipoles. Away from the midplane, even modes can also exhibit pronounced resonant enhancements~\cite{Note1}. The ideal lossless-cavity response becomes singular exactly at cutoff. We therefore restrict the detuning to values that a finite cavity linewidth can resolve, namely to $|\lambdabar_\Delta - \lambdabar_p(L)|/\lambdabar_\Delta \geq 1/(2Q)$ for each mode, with the same quality factor $Q=100$ assumed for all modes.

To elucidate the spatial dependence of RET, Fig.~\ref{fig:Fig3}(b) shows $W(\rho)$ for the three cavity configurations considered in Fig.~\ref{fig:Fig2}. In the quasi-2D electrostatic regime $\Circled{1}$ (blue curve), we obtain two limiting behaviors:
\begin{align}
W^{\Circled{1}}(\rho\ll L)
&\approx
6\left(\frac{\lambdabar_\Delta}{\rho}\right)^6,
\label{Rate_Regime_q2D_1a}\\
W^{\Circled{1}}(\rho\gg \lambdabar_\Delta)
&\approx
\frac{2}{\pi}
\left(\frac{\lambdabar_\Delta}{\lambdabar_1}\right)^2
\frac{\lambdabar_\Delta}{\rho}.
\label{Rate_Regime_q2D_1b}
\end{align}
At short distances [Eq.~\eqref{Rate_Regime_q2D_1a}], the collective contribution of many evanescent modes recovers the familiar $1/\rho^6$ scaling of F\"{o}rster RET in 3D free space~\cite{Multichromophoric_FRET_Light_Harvesting_Complex}. At large distances [Eq.~\eqref{Rate_Regime_q2D_1b}], the exponentially screened in-plane interaction, dominated by the evanescent $p=1$ mode, is masked by the algebraically decaying contribution of the propagating $p=0$ mode to $V_{zz}$. As a result, $W\propto1/\rho$ for $\rho \gg \lambdabar_\Delta$ [blue stars], in contrast to the $1/\rho^2$ far-field behavior in 3D free space~\cite{Daniels2003}. This crossover from near-field 3D electrostatics to effectively 2D radiative transfer highlights the role of the cavity geometry in determining the spatial range of RET. Approaching the first cutoff from below, regime $\Circled{2}$ (magenta curve) retains the same short-distance behavior but develops an extended intermediate region $\lambdabar_\Delta\ll\rho\ll\Lambda_1$, dominated by the nearly resonant evanescent mode $p=1$. In this regime, the two in-plane tensor components have the same leading logarithmic dependence, yielding
\begin{align}
W^{\Circled{2}}
\left(\lambdabar_\Delta\ll\rho\ll\Lambda_1\right)
&\approx
\frac{32}{\pi^2}
\left[
\gamma+\ln\left(\frac{\rho}{2\Lambda_1}\right)
\right]^2.
\label{Rate_Regime_2a}
\end{align}
The resulting squared logarithmic contribution strongly enhances RET over the $p=0$ background [magenta triangles]. Beyond $\Lambda_1$, the evanescent $p=1$ contribution becomes exponentially suppressed, leaving the algebraically decaying $p=0$ background of Eq.~\eqref{Rate_Regime_q2D_1b}, as in regime $\Circled{1}$, but with a smaller amplitude due to the larger cavity length. Crossing the cutoff opens a propagating $p=1$ channel corresponding to regime $\Circled{3}$ (green curve). We obtain
\begin{align}
W^{\Circled{3}}
\left(\lambdabar_\Delta\ll\rho\ll\Lambda_1\right)
&\approx
\frac{32}{\pi^2}
\left[
\gamma+\ln\left(\frac{\rho}{2\Lambda_1}\right)
\right]^2+8,
\label{Rate_Regime_3a}\\
W^{\Circled{3}}\left(\rho\gg\Lambda_1\right)
&\approx
\frac{16}{\pi}\frac{\Lambda_1}{\rho}.
\label{Rate_Regime_3b}
\end{align}
The short-distance behavior and intermediate logarithmic dependence remain similar to those of regime $\Circled{2}$, but the propagating mode introduces a finite imaginary part of the interaction, yielding an additional constant term in the squared amplitude [Eq.~\eqref{Rate_Regime_3a}]. At large distances [Eq.~\eqref{Rate_Regime_3b}], the $p=1$ channel dominates over the $p=0$ background, producing the same $1/\rho$ decay of the RET rate but with a strongly enhanced prefactor proportional to $\Lambda_1\gg\lambdabar_\Delta$. Thus, crossing the cutoff converts the extended but ultimately screened RET enhancement into a genuinely long-range propagating contribution. Finally, when several higher-order cavity modes become propagating, their coherent contributions to the interaction tensor interfere, producing oscillations in $W(\rho)$ governed by the differences between their in-plane wavevectors. As the cavity length increases further at fixed $\Delta$, an increasing number of propagating channels contribute, and the continuum limit $L\to\infty$ recovers the familiar $W\propto1/\rho^2$ far-field scaling of RET in 3D free space~\cite{Note1}.

\emph{Conclusion}---Our results establish how EM boundary conditions and cavity-mode dispersion reshape the spatial dependence of RET, providing a reference for disentangling cavity-confinement effects from those of collective light--matter coupling. A natural next step is to extend this framework to finite molecular layers, as realized in experiments on polariton-mediated energy transfer~\cite{Coles2014,Zhong2016,Zhong2017,Georgiou2021,Dovzhenko2021,cargioli2024active,wu2025}. In this setting, collective strong light--matter coupling could be incorporated by dressing the cavity Green tensor with the molecular polarization response, thus capturing the formation of polaritonic modes within a macroscopic quantum electrodynamics framework~\cite{Dung2002,Barcellona2018}. Such an approach would also allow for mirror losses and molecular dissipation to be included, regularizing the resonant enhancements near cavity-mode cutoffs. Ultimately, this extension could help bridge the gap between local molecular energy-transfer processes and spatially delocalized polaritonic excitations.

\emph{Acknowledgments}---We acknowledge useful discussions with Cyriaque Genet about energy transfer in Fabry-Perot cavity. The authors acknowledge financial support of the Agence Nationale de la Recherche (ANR) under the France 2030 program, with reference ANR-23-EXLU-0004, PEPR LUMA TORNADO. E.F. acknowledges funding from the European Union’s Horizon Europe program through Grant No. 101105267.

\footnotetext[1]{See Supplemental Material for the detailed derivation of the cavity-mediated dipole--dipole interaction, analytical asymptotic expressions for the interaction and RET rate, additional numerical results, and the small- and large-cavity limits.}

\bibliography{biblio_RET_PRL}

\end{document}

\title{Supplemental Material for ``Resonant Energy Transfer in Optical Cavities: Old Wine, New Length Scales''
}
\author{Kunmin Wu}
\affiliation{Université de Strasbourg, CNRS, Institut de Physique et Chimie des Matériaux de Strasbourg, UMR 7504, F-67000 Strasbourg, France}
\author{Eliana Fiorelli}
\affiliation{Université de Strasbourg, CNRS, Institut de Physique et Chimie des Matériaux de Strasbourg, UMR 7504, F-67000 Strasbourg, France}
\author{David Hagenmüller}
\email{david.hagenmuller@ipcms.unistra.fr}
\affiliation{Université de Strasbourg, CNRS, Institut de Physique et Chimie des Matériaux de Strasbourg, UMR 7504, F-67000 Strasbourg, France}
\author{R\'emi Avriller}
\email{remi.avriller@ipcms.unistra.fr}
\affiliation{Université de Strasbourg, CNRS, Institut de Physique et Chimie des Matériaux de Strasbourg, UMR 7504, F-67000 Strasbourg, France}

\begin{abstract}
In this Supplemental Material, we provide detailed derivation of the cavity-mediated dipole--dipole interaction using second-order perturbation theory. We evaluate the contributions of propagating and evanescent cavity modes and derive analytical expressions for the interaction potential and the orientationally averaged resonant energy transfer rate in different spatial regimes. We also present additional numerical results illustrating the role of dipole positions and cavity-mode cutoffs, and examine the limiting cases of strong cavity confinement and the recovery of three-dimensional free-space behavior.
\end{abstract}

\maketitle

\tableofcontents

\section{Theoretical Model and Hamiltonian}

Starting from the minimal-coupling Hamiltonian~\cite{craig1998molecular,garraway2011dicke,vukics2012adequacy} in the Coulomb gauge ($\bm{\nabla}\cdot\vec{A}=0$), we apply the Power--Zienau--Woolley (PZW) unitary transformation~\cite{babiker1974generalization,
power1982quantum} to obtain the multipolar representation. Within the electric-dipole approximation, the electromagnetic field is assumed to be uniform across each molecule. For localized, non-overlapping molecules, neglecting magnetic and higher-multipole couplings, the light--matter interaction can be expressed in terms of the molecular dipole moments and the transverse electric displacement field $\vec{d}(\vec{R})$. The interaction Hamiltonian reads
\begin{equation}
H_{\mathrm{ed}}
=-\frac{1}{\varepsilon_0}
\sum_{j=1,2}
\vec{\mu}_j\cdot
\vec{d}(\vec{R}_j),
\label{Hami:dipole_dipole}
\end{equation}
where $j=1,2$ labels the molecules at positions $\vec{R}_j$, and $\vec{\mu}_j=\mu_j\hat{\mu}_j$ denotes their electric dipole moments, with magnitude $\mu_j$ and orientation $\hat{\mu}_j$. We consider a planar cavity of length $L$ and area $\mathcal S$, with quantization volume $\mathcal V=L\mathcal S$. We write $\vec{R}=(\vec{R}_{\parallel},z)$, where $\vec{R}_{\parallel}=(x,y)$ denotes the in-plane position. The cavity modes are characterized by the three-dimensional (3D) wavevector $\vec{k}=(\vec{k}_{\parallel},\lambdabar_p^{-1})$, where $\vec{k}_{\parallel}=(k_x,k_y)$, $k=\lVert \vec{k}\rVert$ and $k_{\parallel}=\lVert\vec{k}_{\parallel}\rVert$. Here, $\lambdabar_p(L)=L/(p\pi)$, with $p=0,1,2,\ldots$ labeling the longitudinal cavity modes and the convention $\lambdabar_{p=0}^{-1}(L)=0$. The corresponding mode frequencies are $$\omega_p(k_{\parallel})=ck=c\sqrt{k_{\parallel}^2+\lambdabar_p^{-2}(L)}.$$ The transverse displacement field is expanded in cavity modes as
\begin{align}
\vec{d}(\vec{R})
&={\rm i}\sum_{\vec{k},\sigma}
\sqrt{\frac{\hbar c k \varepsilon_0}{2}}
\left[
a_{\vec{k}\sigma}
\vec{v}_{\vec{k}\sigma}(\vec{R})
-a_{\vec{k}\sigma}^{\dagger}
\vec{v}_{\vec{k}\sigma}^{\,*}(\vec{R})
\right],
\label{eq:displacement_field}
\end{align}
where $a_{\vec{k}\sigma}$ is the photon annihilation operator and $\vec{v}_{\vec{k}\sigma}(\vec{R})$ are the normalized cavity mode functions, with $\sigma=1,2$ labeling the two transverse polarizations. These functions are obtained from Cartesian mode functions $u_{\vec{k}a}(\vec{R})$ through the polarization transformation~\cite{Kakazu1994}
\begin{equation}
\vec{v}_{\vec{k}\sigma}(\vec{R})
=\sum_{a=x,y,z}
O_{\sigma a}^{(\vec{k})}
u_{\vec{k}a}(\vec{R})\hat{e}_a,
\label{eq:polarization_basis}
\end{equation}
where
\begin{align}
O_{\sigma a}^{(\vec{k})}=
\begin{pmatrix}
\cos \theta_{\vec{k}} \cos \phi_{\vec{k}}
& \cos \theta_{\vec{k}} \sin \phi_{\vec{k}} & -\sin \theta_{\vec{k}}\\[6pt]
-\sin \phi_{\vec{k}}
& \cos \phi_{\vec{k}} & 0\\[6pt]
\sin \theta_{\vec{k}} \cos \phi_{\vec{k}}
& \sin \theta_{\vec{k}} \sin \phi_{\vec{k}} & \cos \theta_{\vec{k}}
\end{pmatrix}
\end{align}
is an orthogonal matrix, with $\cos\theta_{\vec{k}}=\lambdabar_p^{-1}(L)/k$, $\sin\theta_{\vec{k}}=k_{\parallel}/k$, $\cos\phi_{\vec{k}}=k_x/k_{\parallel}$, and $\sin\phi_{\vec{k}}=k_y/k_{\parallel}$. The first two rows define the transverse polarizations, while the third corresponds to the longitudinal direction. The Cartesian mode functions are given by
\begin{align}
u_{\vec{k}x}(\vec{R})
&=u_{\vec{k}y}(\vec{R})
={\rm i}\sqrt{\frac{2}{\mathcal V}}\,
e^{{\rm i}\vec{k}_{\parallel}\cdot\vec{R}_{\parallel}}
\sin\left(\frac{z}{\lambdabar_p(L)}\right),
\nonumber\\
u_{\vec{k}z}(\vec{R})
&=\sqrt{\frac{2}{(1+\delta_{p,0})\mathcal V}}\,
e^{{\rm i}\vec{k}_{\parallel}\cdot\vec{R}_{\parallel}}
\cos\left(\frac{z}{\lambdabar_p(L)}\right).
\label{eqs:u_xyz}
\end{align}
For two molecules at positions $\vec{R}_j=\vec{R}_{j,\parallel}+z_j\hat{e}_z$, we define their in-plane separation as $\vec{\rho}=\vec{R}_{2,\parallel}-\vec{R}_{1,\parallel}$.
 These mode functions satisfy the boundary conditions at the perfectly conducting mirrors, with the tangential electric field vanishing at $z=0$ and $z=L$. For $p=0$, only the out-of-plane polarization contributes. Within this effective description, the Hamiltonian is written as $H=H_0+H_{\rm ed}$, where $H_0$ describes the uncoupled molecules and cavity radiation field, and $H_{\rm ed}$ is given in Eq.~\eqref{Hami:dipole_dipole}. As shown by Power and Thirunamachandran~\cite{power1982quantum}, the PZW transformation in a cavity eliminates the explicit intermolecular Coulomb and molecule--image interaction potentials from the multipolar Hamiltonian. Instead, their contributions are incorporated into the coupling to the cavity displacement field, whose mode functions satisfy the conducting boundary conditions. This allows the effective dipole--dipole interaction to be derived perturbatively from the light--matter coupling Hamiltonian $H_{\rm ed}$.

We consider the initial and final states
\begin{align}
|i\rangle
&=|e_1,g_2;\mathrm{vac}\rangle,
\nonumber\\
|f\rangle
&=|g_1,e_2;\mathrm{vac}\rangle.
\label{eq:initial_final_state}
\end{align}
Here $|g_j\rangle$ and $|e_j\rangle$ denote the ground and excited states of molecule $j$, respectively. The initial and final states correspond to an excitation transferred from molecule 1 (donor) to molecule 2 (acceptor), with the cavity field remaining in its vacuum state. For resonant energy transfer, $E_i=E_f=\hbar\Delta$, where $\Delta$ is the molecular transition frequency and the ground-state and vacuum energies are taken as zero.

\section{Perturbative Calculation of the Interaction Potential}

\subsection{Second-order transition amplitudes}

The cavity-mediated interaction between the donor and acceptor molecules is obtained from second-order perturbation theory in the light--matter interaction $H_{\rm ed}$. The corresponding transition amplitude follows from the Dyson expansion,
\begin{align}
S_{fi}^{(2)}
&=-\frac{1}{2\hbar^2}
\int dt_1dt_2\,
\langle f|
\mathcal{T}\left[
H_I(t_1)H_I(t_2)
\right]
|i\rangle,
\label{eq:Dyson_second_order}
\end{align}
where
$H_I(t)=e^{{\rm i}H_0t/\hbar}H_{\rm ed}e^{-{\rm i}H_0t/\hbar}$
is the interaction-picture Hamiltonian, and $\mathcal{T}$ is the time-ordering operator,
defined as
\begin{align}
\mathcal{T}[A(t)B(t')]
&=
\Theta(t-t')A(t)B(t')
\nonumber\\
&\quad+
\Theta(t'-t)B(t')A(t),
\end{align}
with $\Theta$ the Heaviside step function. Inserting a complete set of intermediate eigenstates $|\nu\rangle$ of $H_0$, with energies $E_\nu$, and performing the time integrations yields
\begin{align}
S_{fi}^{(2)}
&=-2 {\rm i}\pi\,\delta(E_f-E_i)
\mathcal{T}_{fi}^{(2)},
\end{align}
where the second-order transition matrix element reads
\begin{align}
\mathcal{T}_{fi}^{(2)}
&=
\sum_{\nu}
\frac{
\langle f|H_{\rm ed}|\nu\rangle
\langle\nu|H_{\rm ed}|i\rangle
}{
E_i-E_\nu+{\rm i}0^+
}.
\label{eq:T_second_order}
\end{align}
Here, the infinitesimal positive imaginary part imposes the outgoing-wave boundary condition. We now evaluate this expression for the two intermediate states that contribute to resonant energy transfer between the donor and acceptor.

According to the initial and final states given in Eq.~\eqref{eq:initial_final_state}, the two possible intermediate virtual states are
\begin{align}
\begin{aligned}
    | \nu_+ \rangle = |g_1,g_2;1(\vec{k},\sigma)\rangle , \\
    | \nu_- \rangle = |e_1,e_2;1(\vec{k},\sigma)\rangle ,
\end{aligned}  \label{eq:virtual_states}
\end{align}
which describe both molecules in their ground and excited states with one cavity photon in the state $(\vec{k},\sigma)$, corresponding to the usual emission--absorption and counter-rotating virtual processes, respectively. The corresponding energies are
\begin{align}
    E_{\nu_+} = \hbar c k, \quad E_{\nu_-} = 2\hbar\Delta + \hbar c k.
    \label{energies_inter}
\end{align}
Substituting Eqs.~\eqref{eq:virtual_states} and \eqref{energies_inter} into Eq.~\eqref{eq:T_second_order}, we obtain
\begin{align}
\mathcal{T}_{fi}^{(2)}
&=
\sum_{\mathbf{k},\sigma}
\left[
\frac{
\langle f|H_{\rm ed}|\nu_+\rangle
\langle\nu_+|H_{\rm ed}|i\rangle
}{
\hbar\Delta-\hbar c k+{\rm i}0^+
}
\right.
\nonumber\\
&\qquad\left.
-
\frac{
\langle f|H_{\rm ed}|\nu_-\rangle
\langle\nu_-|H_{\rm ed}|i\rangle
}{
\hbar\Delta+\hbar c k-{\rm i}0^+
}
\right].
\label{eq:T_dipole_dipole}
\end{align}

Using the field expansion in Eq.~\eqref{eq:displacement_field}, the four required light--matter matrix elements are
\begin{align}
& \begin{pmatrix}
\langle \nu_+|H_{\mathrm{ed}}|i\rangle &
\langle f|H_{\mathrm{ed}}|\nu_+\rangle\\[4pt]
\langle \nu_-|H_{\mathrm{ed}}|i\rangle &
\langle f|H_{\mathrm{ed}}|\nu_-\rangle
\end{pmatrix} \label{eq:tensor_element_Hed}
 \\
&= {\rm i}\sqrt{\frac{\hbar c k}{2\varepsilon_0} }
\begin{pmatrix}
\vec{\mu}_{1,ge}\cdot
\vec{v}_{\vec{k}\sigma}^{*}(\vec{R}_1)
&
-\vec{\mu}_{2,eg}\cdot
\vec{v}_{\vec{k}\sigma}(\vec{R}_2)
\\[6pt]
\vec{\mu}_{2,eg}\cdot
\vec{v}_{\vec{k}\sigma}^{*}(\vec{R}_2)
&
-\vec{\mu}_{1,ge}\cdot
\vec{v}_{\vec{k}\sigma}(\vec{R}_1)
\end{pmatrix}. \nonumber 
\end{align}
The transition dipole matrix elements are $\vec{\mu}_{j,eg}=\langle e_j|\vec{\mu}_j|g_j\rangle$ ($j=1,2$), with $\vec{\mu}_{j,ge}=(\vec{\mu}_{j,eg})^*$. Substituting Eq.~\eqref{eq:tensor_element_Hed} into Eq.~\eqref{eq:T_dipole_dipole} and summing over the two transverse polarizations yields the projector $\delta_{ab}-\hat{k}_a\hat{k}_b$, where $\hat{k}_{a}= \vec{k}_a/k$ is the $a$-th component of the unit wavevector. After factoring out the transition-dipole magnitudes, the second-order transition matrix element can be written as
\begin{align}
\mathcal{T}_{fi}^{(2)}
&=
\hat{\mu}_1\cdot
\overleftrightarrow{V}\cdot
\hat{\mu}_2,
\\
\overleftrightarrow{V}
&=\sum_{a,b=x,y,z}V_{ab}\,\hat{e}_a\otimes\hat{e}_b,
\end{align}
The tensor components $V_{ab}$ read
\begin{align}
V_{ab} &= 2\pi V_0\lambdabar_{\Delta}^3 \sum_{\vec{k}}
k (\delta_{ab}-\hat{k}_a\hat{k}_b)
\left[
\frac{u_{\vec{k}a}^{*}(\vec{R}_1)
u_{\vec{k}b}(\vec{R}_2)}
{\lambdabar^{-1}_{\Delta}-k+{\rm i}0^{+}}
\right. \nonumber  \\
&\left.
-\frac{u_{\vec{k}a}(\vec{R}_1)
u_{\vec{k}b}^{*}(\vec{R}_2)}
{\lambdabar^{-1}_{\Delta}+k-{\rm i}0^{+}}
\right],
\label{eq:Vab}
\end{align}
where $V_0=\mu_1\mu_2/(4\pi\varepsilon_0\lambdabar_\Delta^3)$ sets the characteristic interaction energy. Substituting Eq.~\eqref{eqs:u_xyz} into Eq.~\eqref{eq:Vab} and taking the limit $\mathcal S\to\infty$, we replace the sum over the in-plane wavevector $\vec{k}_{\parallel}$ by an integral in polar coordinates. The angular integration is then evaluated using the integral representation of the zeroth-order Bessel function: $$J_{0}(\rho k_{\parallel}) = \frac{1}{\pi} \int_{0}^{\pi} d\theta \; e^{\pm {\rm i} \rho k_{\parallel} \cos\theta}\, ,$$ where $\rho=\lVert\vec{\rho}\rVert$ is the intermolecular distance in the cavity plane. Using the radial Helmholtz equation
$$\left(\partial_{\rho}^{2}
+\rho^{-1}\partial_{\rho}\right)J_{0}(k_{\parallel}\rho)
=-k_{\parallel}^{2}J_{0}(k_{\parallel}\rho)\, ,$$ and exploiting the cylindrical symmetry of the cavity, the effective interaction tensor can be decomposed into in-plane, mixed, and out-of-plane components, expressed as sums over the discrete cavity modes indexed by $p$:
\begin{align}
\overleftrightarrow{V}
&=\begin{pmatrix}V_{\alpha \beta}&V_{\alpha z}\\ V_{z\beta}&V_{zz}\end{pmatrix}
\qquad (\alpha,\beta=x,y) \, ,
\label{eq:tensor_V}
\end{align}
with components
\begin{align}
V_{\alpha \beta}&=\frac{4V_0\lambdabar_\Delta^3}{L}
\sum_{p=0}^\infty W_{\alpha\beta}^{(p)} (z_{1},z_{2})\,
\mathcal D^{(p)}_{\alpha\beta} \,\mathcal I_p(\rho),
\nonumber\\
V_{\alpha z}&=\frac{4V_0\lambdabar_\Delta^3}{L}
\sum_{p=1}^\infty W_{\alpha z}^{(p)}(z_1,z_2)
\frac{\rho_{\alpha}}{\Lp}\partial_\rho\mathcal I_p(\rho),
\nonumber\\
V_{z\beta}&=-\frac{4V_0\lambdabar_\Delta^3}{L}
\sum_{p=1}^\infty W_{z\beta}^{(p)}(z_1,z_2)
\frac{\rho_{\beta}}{\Lp}\partial_\rho\mathcal I_p(\rho),
\nonumber\\
V_{zz}&=-\frac{4V_0\lambdabar_\Delta^3}{L}
\sum_{p=0}^\infty\frac{W_{zz}^{(p)}(z_1,z_2)}{1+\delta_{p,0}}
\left(\partial_\rho^2+\frac{1}{\rho}\partial_\rho\right)\mathcal I_p(\rho).
\label{pot_elements}
\end{align}
where $\rho_{\alpha}=\hat{\rho}\cdot\hat{e}_{\alpha}$ ($\alpha=x,y$) and $\hat{\rho}=\vec{\rho}/\rho$. The auxiliary function 
\begin{align}
    \mathcal{I}_{p}(\rho>0) 
    = \int_{0}^{\infty} \! dk_{\parallel}\frac{ -k_{\parallel} J_{0}(\rho k_{\parallel}) }{ k_{\parallel}^{2} -  \lambdabar_{\Delta}^{-2} + \lambdabar^{-2}_{p}(L)  - {\rm i}0^{+}}  \label{eq:integral_I}
\end{align}
encapsulates the integral over the magnitude of the in-plane wavevector $k_{\parallel}$. The longitudinal mode functions entering Eq.~\eqref{pot_elements} are given by
\begin{align}
W_{\alpha \beta}^{(p)}(z_{1},z_{2})&=\sin\left(\frac{z_{1}}{\lambdabar_p(L)}\right)\sin\left(\frac{z_{2}}{\lambdabar_p(L)}\right),
\nonumber\\
W_{\alpha z}^{(p)}(z_{1},z_{2})&=\sin\left(\frac{z_{1}}{\lambdabar_p(L)}\right)\cos\left(\frac{z_{2}}{\lambdabar_p(L)}\right),
\nonumber\\
W_{z\beta}^{(p)}(z_{1},z_{2})&=\cos\left(\frac{z_{1}}{\lambdabar_p(L)}\right)\sin\left(\frac{z_{2}}{\lambdabar_p(L)}\right),
\nonumber\\
W_{zz}^{(p)}(z_{1},z_{2})&=\cos\left(\frac{z_{1}}{\lambdabar_p(L)}\right)\cos\left(\frac{z_{2}}{\lambdabar_p(L)}\right),
\label{eq:longitudinal_profiles}
\end{align}
The transverse differential operator reads
\begin{align}
\mathcal D^{(p)}_{\alpha \beta}
&=\delta_{\alpha \beta}\left[\lambdabar^{-2}_p(L)-\partial_\rho^2\right]
+\rho_{\alpha}\rho_{\beta}
\left(\partial_\rho^2-\frac{\partial_\rho}{\rho}\right).
\end{align}
It is symmetric under $\alpha\leftrightarrow \beta$, as required by rotational symmetry in the cavity plane.

\subsection{Propagating and evanescent modes}

In the limit ${\rm i}0^{+}\to 0$, the poles of the integrand in Eq.~\eqref{eq:integral_I} lie on either the imaginary or real axis, depending on whether $\lambdabar_{p}(L)<\lambdabar_{\Delta}$ or $\lambdabar_{p}(L)>\lambdabar_{\Delta}$, respectively. The threshold $\lambdabar_p(L)=\lambdabar_\Delta$ corresponds to the resonance condition $\Delta=\omega_p(0)$, or equivalently $\Lone/\lambdabar_\Delta=p$.

For $\lambdabar_p(L)<\lambdabar_\Delta$, corresponding to $p>\Lone/\lambdabar_\Delta$, the pole lies on the imaginary axis and is associated with evanescent modes, which mediate energy transfer through virtual photons. The integral evaluates to
\begin{align}
\mathcal{I}_{p>\frac{\Lone}{\lambdabar_{\Delta}}}
&= -K_{0}\left(\frac{\rho}{\LDgen{p}}\right), 
\end{align}
where the emergent in-plane length scale is
\begin{align}
\LDgen{p}
= \frac{ \lambdabar_{\Delta} }{ \sqrt{ \left| \left(\frac{\lambdabar_{\Delta}}{\Lp}\right)^{2}-1 \right|} }  = \lambdabar_{\Delta} | \vphi{p} |. \label{eq:transverse_length_scale}
\end{align}
For the analytic continuation we introduce the complex auxiliary function $\chi(u)=1/\sqrt{u^2-1}$, distinct from the real positive function $\varphi(u)=1/\sqrt{|1-u^2|}$ used in the main text. This auxiliary function
is real for \textit{evanescent modes} and purely imaginary for \textit{propagating modes}.

In contrast, for $\lambdabar_p(L)>\lambdabar_\Delta$, corresponding to $p<\Lone/\lambdabar_{\Delta}$, the pole lies on the real axis and is associated to \textit{propagating modes} that mediate energy transfer through real photons. 
With the outgoing-wave prescription fixed by the $-{\rm i}0^+$ in Eq.~\eqref{eq:integral_I}, the Sokhotski--Plemelj identity gives
\begin{align}
\mathcal{I}_{p<\frac{\Lone}{\lambdabar_{\Delta}}}
= -{\rm i}\frac{\pi}{2}H_{0}^{(1)}
\left(\frac{\rho}{\LDgen{p}}\right),
\end{align}
where $H_n^{(1)}(x)=J_n(x)+{\rm i}Y_n(x)$ is the Hankel function of the first kind. The two regimes are related by analytic continuation:
\begin{align}
K_n(z)={\rm i}^{n+1}\frac{\pi}{2}H_n^{(1)}({\rm i}z),
\quad n\in\mathbb{N}.
\end{align}
Thus, despite representing distinct evanescent and propagating modes, both solutions can be expressed in a unified form:
\begin{align}
\mathcal{I}_{p}(\rho>0) =
\left\{ 
\begin{aligned}
    & -K_{0}\left(\frac{\rho}{\LDgen{p}}\right), \; p>\frac{\Lone}{\lambdabar_{\Delta}}  \\
    & -K_{0}\left(-{\rm i} \frac{\rho}{\LDgen{p}}\right), \; p<\frac{\Lone}{\lambdabar_{\Delta}}
\end{aligned} , \right. \label{eq:integral_I_solution}
\end{align}
where the modified Bessel-function argument is real for evanescent modes and imaginary for propagating modes. Substituting Eq.~\eqref{eq:integral_I_solution} into the effective potential Eq.~\eqref{pot_elements}, and using Bessel-function identities
\begin{align}
     \partial_{u} K_{0}(u) &= -K_{1}(u) \nonumber \\
     \partial^{2}_{u} K_{0}(u) &= \frac{K_{0}(u) + K_{2}(u)}{2}, \label{eq:Bessel_function_identities}
\end{align}
the potential can be expressed as separate sums over propagating and evanescent modes as
\begin{widetext}
\begin{align}
(\overleftrightarrow{V})_{ab}= \frac{4V_0\lambdabar_\Delta}{\pi\Lone}
\Bigg[
\sum_{\substack{p\geq0\\p<\Lone/\lambdabar_\Delta}}
V_{ab}^{(p)}\left(z_{1},z_{2},-{\rm i}\frac{\rho}{\LDgen{p}}\right)+\sum_{\substack{p>\Lone/\lambdabar_\Delta}}
V_{ab}^{(p)}\left(z_{1},z_{2},\frac{\rho}{\LDgen{p}}\right)
\Bigg],\label{eq:Vab2}
\end{align}
where ($a,b=x,y,z$), and where the first and second sums contain the propagating and evanescent modes respectively.
The behavior of the interaction potential at the exact mode cutoffs ($\lambdabar_p(L)=\lambdabar_\Delta$) is obtained as a limiting case of the previous expression (see next section).
%the exact cutoff is understood as a limiting case.
The mode-dependent components read
\begin{align}
V_{\alpha \beta}^{(p)}(z_{1},z_{2},\trho)
&= -\frac{W_{\alpha \beta}^{(p)}(z_{1},z_{2})}{\chi^2_{p}(L,\Delta)}
\Bigg\{
\rho_{\alpha}\rho_{\beta} K_{2}(\trho)
+ \delta_{\alpha \beta}
\left[
\frac{1+2\chi^2_{p}(L,\Delta)}{2} K_{0}(\trho)
-\frac{1}{2} K_{2}(\trho)
\right]
\Bigg\},
\label{eq:Vij}\\[6pt]
V_{\alpha z}^{(p)}(z_1,z_2,\trho)
&=W_{\alpha z}^{(p)}(z_1,z_2)
\frac{\eta_p\lambdabar_\Delta}{\Lp|\chi_p(L,\Delta)|}
\rho_{\alpha}K_1(\trho),\\[6pt]
V_{z\beta}^{(p)}(z_1,z_2,\trho)
&=-W_{z\beta}^{(p)}(z_1,z_2)
\frac{\eta_p\lambdabar_\Delta}{\Lp|\chi_p(L,\Delta)|}
\rho_{\beta}K_1(\trho),
\label{eq:Vzj}\\[6pt]
V_{zz}^{(p)}(z_{1},z_{2},\trho)
&= \frac{W_{zz}^{(p)}(z_{1},z_{2})}
{(1+\delta_{p,0})\chi^2_{p}(L,\Delta)}
K_{0}(\trho).
\label{eq:Vzz}
\end{align}
\end{widetext}
where ($\alpha,\beta=x,y$). Here $\eta_p=1$ for evanescent modes and $\eta_p=-{\rm i}$ for propagating modes, accounting for the analytic continuation of the radial derivative. In keeping with the main-text notation $\tilde{\rho}_p=\rho/\LDgen{p}$, we use $\trho=\eta_p\tilde{\rho}_p$. Equivalently, the in-plane interaction takes the form used
in the main text:
\begin{align}
V_{\alpha \beta}(z_1,z_2,\vec{\rho})
&=V_0\sum_{p=1}^{\infty}\sin\left(\frac{z_{1}}{\lambdabar_p(L)}\right)\sin\left(\frac{z_{2}}{\lambdabar_p(L)}\right)
\nonumber\\
&\quad\times\left[f_p(\tilde{\rho}_p)\delta_{\alpha \beta}
+g_p(\tilde{\rho}_p)\rho_{\alpha}\rho_{\beta}\right],
\label{main_text_exp}
\end{align}
where the radial functions are explicitly given by
\begin{align}
f_p(\tilde{\rho}_p)
&=-\frac{2\lambdabar_\Delta}{\pi\Lone}
\frac{\left[1+2\chi^2_{p}(L,\Delta)\right] K_0(\trho)-K_2(\trho)}{\chi^2_{p}(L,\Delta)}
\nonumber\\
g_p(\tilde{\rho}_p)
&=-\frac{4\lambdabar_\Delta}{\pi\Lone}
\frac{K_2(\trho)}{\chi^2_{p}(L,\Delta)}.
\end{align}
Ref.~\cite{kobayashi1995resonant} also derived the effective potential using an analogous approach, but with a time-reversed integration contour, resulting in the opposite sign for the imaginary part of $\overleftrightarrow{V}$. In the next section, we analyze the different regimes of the interaction tensor.

\section{Asymptotic Behavior of the Cavity-Mediated Dipole--Dipole Interaction}

We derive the asymptotic behavior of the interaction tensor in the spatial regimes discussed in the main text. For simplicity, we take $z_1=z_2=L/2$ and $\vec{\rho}=\rho\hat{e}_x$. The tensor is then diagonal: only odd modes contribute to the in-plane components, whereas even modes (including $p=0$) contribute to $V_{zz}$. We focus on $V_{xx}$ and $V_{zz}$; the corresponding results for $V_{yy}$ follow from Eq.~\eqref{eq:Vij} by taking $\rho_{y}=0$ instead of $\rho_{x}=1$. Some useful asymptotic expansions of the modified Bessel functions are
\begin{align}
K_0(x)&\approx-\gamma-\ln(x/2), && x\ll1,\nonumber\\
K_2(x)&\approx 2/x^2, && x\ll1,\nonumber\\
K_0(-{\rm i}x)&\approx-\gamma-\ln(x/2)+{\rm i}\pi/2, && x\ll1,\nonumber\\
K_n(x)&\approx\pi\mathcal F_{\rm ev}(x), && x\gg1,\nonumber\\
K_n(-{\rm i}x)&\approx\pi\mathcal F_{\rm pr}(x), && x\gg1,
\label{eq:asymptotic_Bessel_function}
\end{align}
where $x>0$, $\gamma$ is the Euler--Mascheroni constant, $\mathcal F_{\rm ev}(x)=e^{-x}/\sqrt{2\pi x}$, and $\mathcal F_{\rm pr}(x)=e^{{\rm i}(x+\pi/4)}/\sqrt{2\pi x}$. The last two expressions hold for fixed order $n$. Throughout the following analysis, we consider the ideal lossless-cavity limit; a finite cavity linewidth would regularize the singular behavior at the mode cutoffs. In the figures, we restrict the detuning to $|\lambdabar_\Delta - \lambdabar_p(L)|/\lambdabar_\Delta \geq 1/(2Q)$ for each mode, namely to the smallest detuning resolved by the cavity with the same quality factor $Q=10^2$ for all modes.

\subsection{Off-resonant regime}

We first consider the off-resonant regime $\Circled{1}$, where $\Delta\ll\omega_p(0)$ for all $p\geq1$. Then $\lambdabar_\Delta\gg\lambdabar_p(L)$, $\chi_p(L,\Delta)\simeq\lambdabar_p(L)/\lambdabar_\Delta\ll1$, and $\LDgen{p}\simeq\lambdabar_p(L)=L/(p\pi)$. Consequently, the evanescent Bessel functions have arguments $\rho/\LDgen{p}\simeq p\pi\rho/L$. Their exponential decay suppresses the modes with $p\gg L/(\pi\rho)$.

For $\rho\ll L\ll\lambdabar_\Delta$, many evanescent modes contribute and their sum can be approximated by an integral. The resulting terms of the form $\int_0^\infty dq\,q^2K_n(q\rho)$ reproduce the 3D electrostatic dipole--dipole tensor. In particular, Eqs.~\eqref{eq:Vij} and \eqref{eq:Vzz} give
\begin{align}
\frac{V_{xx}}{V_0}&\approx-2\frac{\lambdabar_\Delta^3}{\rho^3},\nonumber\\
\frac{V_{zz}}{V_0}&\approx\frac{\lambdabar_\Delta^3}{\rho^3}-{\rm i}\frac{\lambdabar_\Delta}{\Lone}.
\label{eq:asym_V_nf}
\end{align}
The leading real terms arise from the high-index evanescent modes. The constant imaginary term in $V_{zz}$ is the leading near-field contribution of the propagating $p=0$ mode. Similarly, $V_{yy}/V_0\approx\lambdabar_\Delta^3/\rho^3$, as follows from Eq.~\eqref{eq:Vij}. The leading $1/\rho^3$ terms also apply outside the off-resonant regime whenever $\rho\ll\min(L,\lambdabar_\Delta)$.

At larger distances, all modes with $p\geq1$ are evanescent and the in-plane interaction is dominated by the least evanescent mode, $p=1$. For $\rho \gg \Lambda_1(L,\Delta)\approx \lambdabar_1(L)$, substituting the large-argument asymptotics of Eq.~\eqref{eq:asymptotic_Bessel_function} into Eq.~\eqref{eq:Vij}, we obtain
\begin{align}
\frac{V_{xx}}{V_0}&\approx-4\left(\frac{\lambdabar_\Delta}{\Lone}\right)^3\mathcal F_{\rm ev}\left(\frac{\rho}{\LDgen{1}}\right).
\label{eq:Vij_ev}
\end{align}
up to relative corrections of order $\LDgen{1}/\rho$.
%Here $\chi_1^{-2}\simeq(\lambdabar_\Delta/\lambdabar_{1})^2\gg1$, so that the anisotropic term dominates $V_{xx}$; in contrast, $V_{yy}/V_0\approx-4(\lambdabar_\Delta/\lambdabar_{1})\mathcal F_{\rm ev}(\rho/\Lambda_{1})$. 
For $V_{zz}$, the least evanescent even mode is $p=2$, but its contribution is exponentially suppressed compared with the propagating $p=0$ mode. In the far-field limit $\rho \gg \lambdabar_\Delta \gg L$, Eq. \eqref{eq:Vzz} gives
\begin{align}
\frac{V_{zz}}{V_0}&\approx-\frac{2\lambdabar_\Delta}{\Lone}\mathcal F_{\rm pr}\left(\frac{\rho}{\lambdabar_\Delta}\right).
\label{eq:Vzz_offres_ff}
\end{align}
Thus, in this regime the in-plane interactions are exponentially screened, while the out-of-plane interaction exhibits an oscillatory $1/\sqrt{\rho}$ decay.

\subsection{Intermediate-distance behavior near mode cutoffs}

We next consider the vicinity of the cutoff of a generic odd mode $p$, where $\lambdabar_p(L)\simeq\lambdabar_\Delta$ and $\LDgen{p}\gg\lambdabar_\Delta$. Below the cutoff (regime $\Circled{2}$), $\chi_p(L,\Delta)=\LDgen{p}/\lambdabar_\Delta\gg1$. In the intermediate regime $\lambdabar_\Delta\ll\rho\ll\LDgen{p}$, the argument $x=\rho/\LDgen{p}$ is small. Applying the small-argument asymptotics of Eq.~\eqref{eq:asymptotic_Bessel_function} to Eq.~\eqref{eq:Vij}, the nearly resonant mode yields the leading logarithmic contribution
\begin{align}
\frac{V_{xx}}{V_0}&\approx\frac{4\lambdabar_\Delta}{\pi\Lone}\left[\gamma+\ln\left(\frac{\rho}{2\LDgen{p}}\right)\right].
\label{eq:Vij_log}
\end{align}
The same leading expression holds for $V_{yy}$. Higher modes are evanescent with finite characteristic lengths and are suppressed in this distance range; lower propagating odd modes provide an oscillatory background, but do not share the logarithmic behavior. 

At the cavity midplane the nearly resonant odd mode does not contribute to $V_{zz}$. Instead, the out-of-plane interaction is governed by the propagating lower even modes $q=0,2,\ldots,p-1$. The lower propagating modes are nonresonant near the $p$-th cutoff. Applying the large-argument asymptotics of Eq.~\eqref{eq:asymptotic_Bessel_function} to Eq.~\eqref{eq:Vzz} for $\rho\gg\max_{q<p}\LDgen{q}$, we obtain
\begin{align}
\frac{V_{zz}}{V_0}&\approx\frac{4\lambdabar_\Delta}{\Lone}
\sum_{\substack{0\leq q<p\\q\,{\rm even}}}
\frac{\mathcal F_{\rm pr}[\rho/\LDgen{q}]}{(1+\delta_{q,0})\chi_q^2(L,\Delta)}.
\label{eq:Vzz_ir}
\end{align}
Evanescent even modes with $q>p$ give exponentially decaying corrections. Unlike $V_{xx}$, the interaction $V_{zz}$ therefore has no logarithmic enhancement associated with the nearby odd-mode cutoff.

Above the cutoff (regime $\Circled{3}$), the same odd mode becomes propagating. Applying analytic continuation to Eq.~\eqref{eq:Vij} and using the small-argument asymptotics [Eq.~\eqref{eq:asymptotic_Bessel_function}], we obtain
\begin{align}
\frac{V_{xx}}{V_0}&\approx\frac{4\lambdabar_\Delta}{\pi\Lone}
\left[\gamma+\ln\left(\frac{\rho}{2\LDgen{p}}\right)-{\rm i}\frac{\pi}{2}\right].
\label{eq:Vij_log_pr}
\end{align}
The leading contribution to $V_{yy}$ is identical, and $V_{zz}$ retains the nonresonant even-mode background of Eq.~\eqref{eq:Vzz_ir}. Thus, in the intermediate regime $\lambdabar_\Delta\ll\rho\ll\LDgen{p}$, the real part of the near-resonant in-plane interaction retains its logarithmic dependence on both sides of the cutoff, while an additional constant imaginary contribution arises above the cutoff.

Note that, unlike $V_{xx}$ near an odd-mode cutoff, $V_{zz}$ does not exhibit a logarithmic enhancement near an even-mode cutoff. Indeed, for a nearly resonant even mode $p\geq2$, Eq.~\eqref{eq:Vzz} contains the factor $\chi_p^{-2}K_0(\zeta_p)$. As the cutoff is approached, $|\chi_p^{-2}|=[\lambdabar_\Delta/\LDgen{p}]^2$ vanishes faster than $K_0(\zeta_p)$ diverges logarithmically, and the contribution of the nearly resonant mode therefore vanishes. Consequently, $V_{zz}$ remains governed by the lower propagating even modes, with the same leading form as Eq.~\eqref{eq:Vzz_ir}, now with $p$ even. This behavior is illustrated in Fig.~\ref{fig:Vzz_Vxx}(a,b), which compares the exact $\operatorname{Re}V_{zz}$ at the cavity midplane on either side of the $p=2$ cutoff with the electrostatic near-field approximation [Eq.~\eqref{eq:asym_V_nf}] and the far-field contribution of the propagating $q=0$ mode.

\subsection{Large-distance behavior and propagating-mode interference}

We continue to consider the vicinity of the cutoff of a generic odd mode $p$. At large separations $\rho\gg\LDgen{p}$, the large-argument asymptotics of Eq.~\eqref{eq:asymptotic_Bessel_function} show that the contribution of the nearly resonant mode is exponentially suppressed below the cutoff, whereas above the cutoff it becomes oscillatory and decays as $1/\sqrt{\rho}$. The complete interaction also includes contributions from lower propagating modes. Applying the same asymptotics to these modes, the far-field in-plane interaction below the cutoff reads
\begin{align}
\frac{V_{xx}}{V_0}
&\approx-\frac{4\lambdabar_\Delta}{\Lone}
\sum_{\substack{1\leq q<p\\q\,{\rm odd}}}
\left[1+\frac{1}{\chi_q^2(L,\Delta)}\right]
\mathcal F_{\rm pr}\left(\frac{\rho}{\LDgen{q}}\right).
\label{eq:Vij_exp_osci}
\end{align}
The out-of-plane component $V_{zz}$ is given by Eq.~\eqref{eq:Vzz_ir}. Above the cutoff, the newly propagating mode $p$ must also be included in the sum of Eq.~\eqref{eq:Vij_exp_osci}. The expression for $V_{yy}$ follows analogously, without the $\chi_q^{-2}$ term. The sums in Eqs.~\eqref{eq:Vzz_ir} and \eqref{eq:Vij_exp_osci} account for interference between propagating modes.

\begin{figure}[t]
\centering
\includegraphics[width=1.0\linewidth]{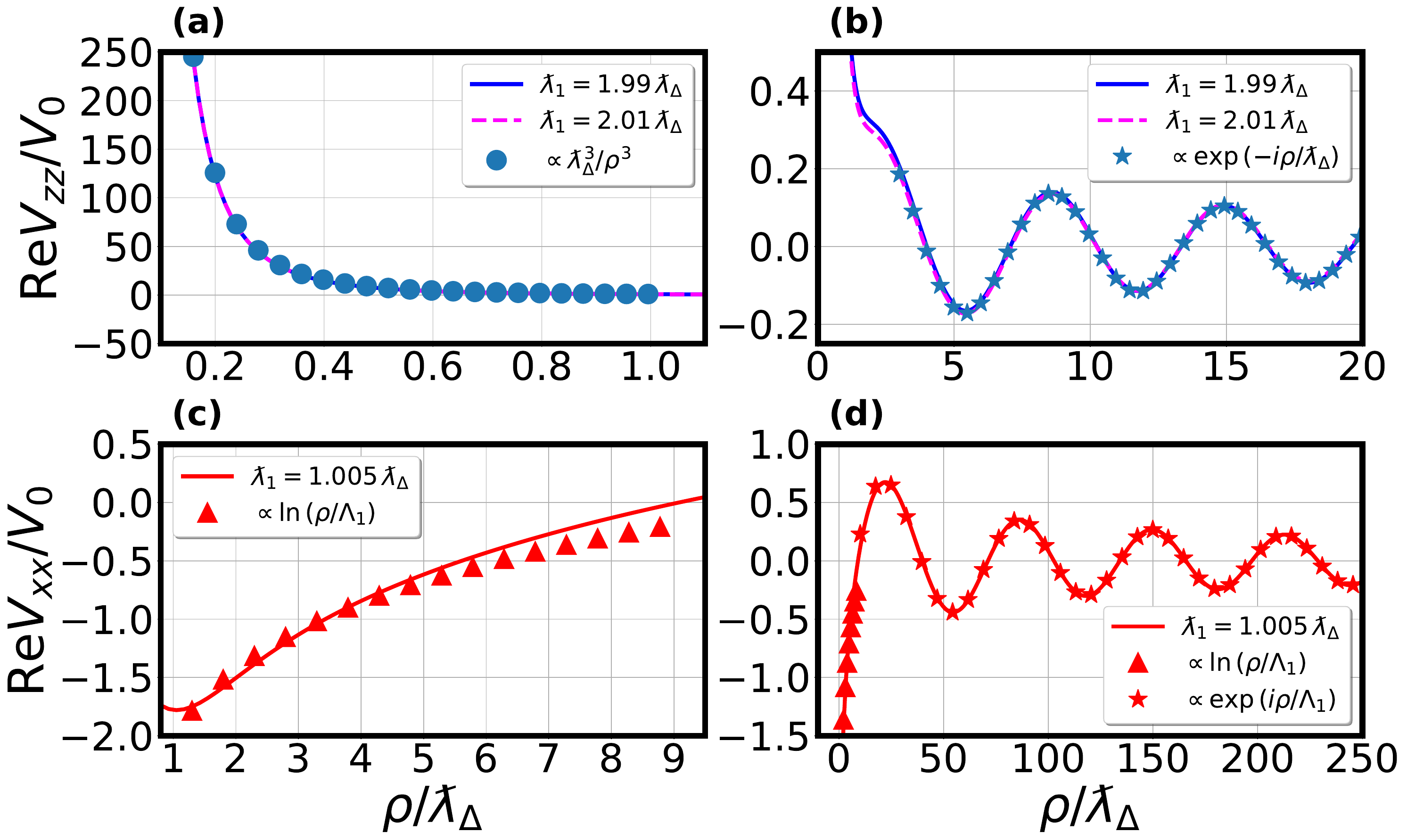}

\caption{Normalized real parts of the interaction potentials, $\operatorname{Re}V_{zz}/V_0$ and $\operatorname{Re}V_{xx}/V_0$, versus normalized in-plane separation $\rho/\lambdabar_\Delta$. (a,b) $V_{zz}$ at the cavity midplane ($z_1=z_2=L/2$), near the $p=2$ cutoff, for $\Lone=1.99\lambdabar_\Delta$ (blue) and $\Lone=2.01\lambdabar_\Delta$ (dashed magenta). 
Numerical evaluations of the full cavity mode sum are compared with the near-field electrostatic approximation [Eq.~\eqref{eq:asym_V_nf}, circles] and the far-field contribution of the propagating $q=0$ mode (stars). (c,d) $V_{xx}$ for $z_1=0.3L$ and $z_2=0.7L$, just above the $p=1$ cutoff ($\Lone=1.005\lambdabar_\Delta$). 
Numerical evaluations of the full cavity mode sum (red) are compared with the intermediate-distance logarithmic approximation [Eq.~\eqref{eq:Vij_log_pr}, triangles] and the far-field propagating-mode approximation [Eq.~\eqref{eq:Vij_exp_osci}, stars], including the newly propagating $p=1$ mode and the corresponding longitudinal mode profiles.}
\label{fig:Vzz_Vxx}
\end{figure}

Figures~\ref{fig:Vzz_Vxx}(c,d) illustrate the interaction away from the cavity midplane, for $z_1=0.3L$ and $z_2=0.7L$, just above the $p=1$ cutoff. Including the longitudinal mode profiles $W_{xx}^{(q)}(z_1,z_2)$ in Eqs.~\eqref{eq:Vij_log_pr} and \eqref{eq:Vij_exp_osci}, we recover the logarithmic behavior of $\operatorname{Re}V_{xx}$ at intermediate distances and its oscillatory $1/\sqrt{\rho}$ decay in the far field, respectively. More generally, away from the midplane, the mode profiles in Eq.~\eqref{eq:longitudinal_profiles} allow both even and odd modes to contribute to the in-plane and out-of-plane interactions. Even modes can therefore produce additional logarithmic enhancements of the in-plane interaction near their cutoffs, while the $\chi_p^{-2}$ prefactor in Eq.~\eqref{eq:Vzz} suppresses the corresponding cutoff contribution to $V_{zz}$.

\section{Rotationally Averaged Rate of Resonance Energy Transfer}

We now examine how the asymptotic behavior of the cavity-mediated interaction derived in Sec.~III affects the RET rate. The orientational average is performed independently
over the directions of the two molecular transition
dipoles, keeping their positions fixed.
Writing each unit dipole vector as
$\hat{\mu}_j=(\sin\theta_j\cos\phi_j,
\sin\theta_j\sin\phi_j,\cos\theta_j)$,
with $j=1,2$, we define
\begin{align}
\langle F\rangle
&=\frac{1}{(4\pi)^2}
\int d\Omega_1\,d\Omega_2\,
F(\hat{\mu}_1,\hat{\mu}_2),
\end{align}
where $d\Omega_j=\sin\theta_j\,d\theta_j\,d\phi_j$,
with $\theta_j\in[0,\pi]$ and
$\phi_j\in[0,2\pi]$. For independently and isotropically distributed dipole orientations, we have
\begin{align}
\left\langle
\hat{\mu}_{j}^{a}
\hat{\mu}_{j}^{b}
\right\rangle
=\frac{1}{3}\delta_{ab}.
\end{align}
Since the two orientations are statistically
independent, their joint average factorizes:
\begin{align}
\left\langle
\hat{\mu}_{1}^{a}
\hat{\mu}_{2}^{b}
\hat{\mu}_{1}^{c}
\hat{\mu}_{2}^{d}
\right\rangle
=\frac{1}{9}\delta_{ac}\delta_{bd}.
\label{eq:random_rotaional_average_fourth_order}
\end{align}
Writing the dipole--dipole interaction as
$V_{12}=\hat{\mu}_1\cdot
\overleftrightarrow{V}\cdot
\hat{\mu}_2$, we obtain
\begin{align}
\left\langle |V_{12}|^2\right\rangle
=\frac{1}{9}
\sum_{a,b}|V_{ab}|^2=\frac{1}{9}
\operatorname{Tr}\left(
\overleftrightarrow{V}
\overleftrightarrow{V}^{\dagger}
\right)
\equiv\frac{V_0^2}{9}W,
\label{eq:averaged_rate}
\end{align}
where $W$ characterizes the orientationally averaged RET rate. For molecules in the cavity midplane and $\vec{\rho}=\rho\hat{e}_x$, the interaction tensor is diagonal, yielding
\begin{align}
W=\frac{|V_{xx}|^2+|V_{yy}|^2+|V_{zz}|^2}{V_0^2}.
\label{eq:W_diagonal}
\end{align}
We use the results of Sec.~III to obtain analytical expressions for $W$ in the different spatial regimes.

At short distances, $\rho\ll\min(L,\lambdabar_\Delta)$, the interaction recovers the electrostatic free-space limit [Eq.~\eqref{eq:asym_V_nf}], giving
\begin{align}
W&\approx6\left(\frac{\lambdabar_\Delta}{\rho}\right)^6.
\label{eq:W_nf}
\end{align}
This is the leading term of the free-space result~\cite{andrews1989unified,craig1998molecular,jenkins2004quantum},
\begin{align}
W_{\rm free}&=6\left(\frac{\lambdabar_\Delta}{\rho}\right)^6+2\left(\frac{\lambdabar_\Delta}{\rho}\right)^4+2\left(\frac{\lambdabar_\Delta}{\rho}\right)^2.
\label{eq:W_free}
\end{align}
We next consider the vicinity of an odd-mode cutoff $p$, where $\LDgen{p}\gg\lambdabar_\Delta$. In the intermediate regime $\lambdabar_\Delta\ll\rho\ll\LDgen{p}$, the logarithmic contributions to $V_{xx}$ and $V_{yy}$ dominate over the nonresonant $V_{zz}$ background. Using Eqs.~\eqref{eq:Vij_log} and \eqref{eq:Vij_log_pr}, we obtain, below the cutoff,
\begin{align}
W&\approx\frac{32}{\pi^2p^2}\left[\gamma+\ln\left(\frac{\rho}{2\LDgen{p}}\right)\right]^2,
\label{eq:W_ir_ev}
\end{align}
whereas above the cutoff,
\begin{align}
W&\approx\frac{32}{\pi^2p^2}\left\{\left[\gamma+\ln\left(\frac{\rho}{2\LDgen{p}}\right)\right]^2+\frac{\pi^2}{4}\right\}.
\label{eq:W_ir}
\end{align}
The additional constant above the cutoff originates from the imaginary part of the propagating-mode interaction. These expressions capture the leading cutoff-enhanced contribution to RET on either side of resonance.

\begin{figure}[t]
\centering
\includegraphics[width=1.0\linewidth]{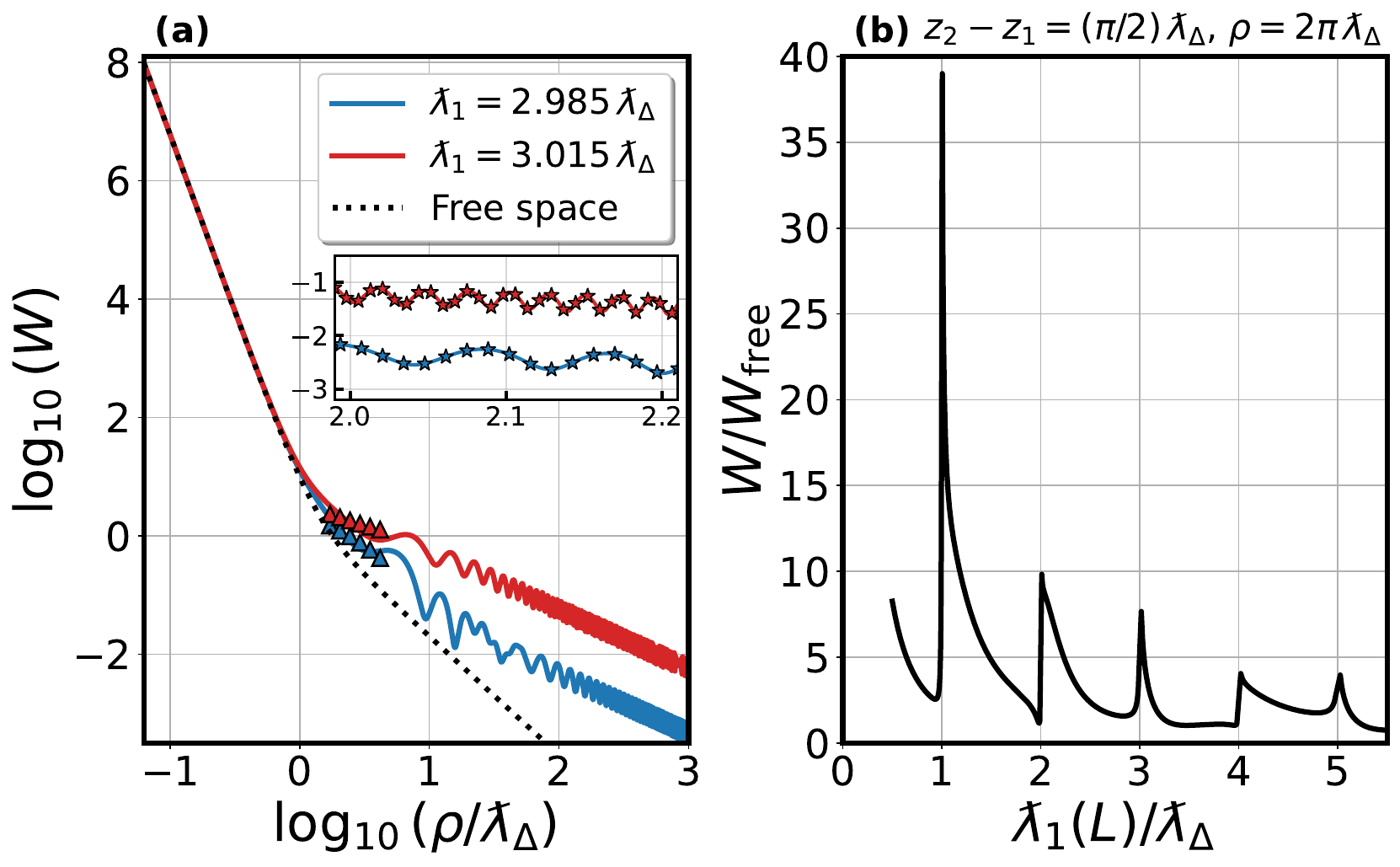}
\caption{(a) RET rate $W$ versus the normalized in-plane separation $\rho/\lambdabar_\Delta$ on logarithmic scales, near the $p=3$ cutoff. The blue curve corresponds to $\Lone=2.985\lambdabar_\Delta$ (below the cutoff), with intermediate- and far-field approximations from Eq.~\eqref{eq:W_ir_ev} (triangles) and Eq.~\eqref{eq:W_ff_osc} (stars; main panel and inset). The red curve corresponds to $\Lone=3.015\lambdabar_\Delta$ (above the cutoff), with approximations from Eq.~\eqref{eq:W_ir} (triangles) and \eqref{eq:W_ff} (stars). The black dotted curve shows the free-space rate. (b) RET rate $W$, normalized by its free-space value $W_{\rm free}$, versus $\Lone/\lambdabar_\Delta$ for $\rho=2\pi\lambdabar_\Delta$ and $z_{1,2}=L/2\mp\pi\lambdabar_\Delta/4$. The curve is shown for $\lambdabar_\Delta/2 < \lambdabar_1(L)$ for which the two molecules lie inside the cavity $0<z_{1,2}<L$.}
\label{fig:rates}
\end{figure}

At large distances, $\rho\gg\LDgen{p}$, the nearly resonant mode becomes exponentially suppressed below the cutoff, whereas above the cutoff it contributes to the propagating far field. More generally, when several modes propagate, their contributions interfere. Using the far-field asymptotics of Sec.~III, we introduce
\begin{align}
A(\rho)&=\sum_{\substack{q\geq1,\;q\,{\rm odd}\\q<\Lone/\lambdabar_\Delta}}\mathcal F_{\rm pr}\left(\frac{\rho}{\LDgen{q}}\right),\nonumber\\
B(\rho)&=\sum_{\substack{q\geq1,\;q\,{\rm odd}\\q<\Lone/\lambdabar_\Delta}}\frac{\mathcal F_{\rm pr}(\rho/\LDgen{q})}{\chi_q^2(L,\Delta)},\nonumber\\
C(\rho)&=\sum_{\substack{q\geq0,\;q\,{\rm even}\\q<\Lone/\lambdabar_\Delta}}\frac{\mathcal F_{\rm pr}(\rho/\LDgen{q})}{(1+\delta_{q,0})\chi_q^2(L,\Delta)},
\label{eq:ABC_ff}
\end{align}
which give
\begin{align}
W&\approx16\left(\frac{\lambdabar_\Delta}{\Lone}\right)^2\left[|A+B|^2+|A|^2+|C|^2\right].
\label{eq:W_ff_osc}
\end{align}
This expression retains interference between propagating modes contributing to the same tensor components. In particular, immediately above an odd-mode cutoff, the nearly resonant mode dominates the far-field interaction for $\LDgen{p}\gg\lambdabar_\Delta$, yielding
\begin{align}
W&\approx\frac{16}{\pi p^2}\frac{\LDgen{p}}{\rho},\qquad\rho\gg\LDgen{p}.
\label{eq:W_ff}
\end{align}
The resulting $1/\rho$ decay contrasts with the $1/\rho^2$ far-field behavior of RET in 3D free space. Below the cutoff, lower propagating modes can still contribute, so the rate is not necessarily exponentially suppressed.

Figure~\ref{fig:rates}(a) illustrates these results near the $p=3$ cutoff. Below the cutoff (blue), the intermediate logarithmic behavior eventually crosses over to the far field governed by the propagating $p=1$ mode. Above the cutoff (red), the additional propagating $p=3$ mode produces a strongly enhanced far-field contribution, with interference between the two modes described by Eq.~\eqref{eq:W_ff_osc}. Figure~\ref{fig:rates}(b) illustrates the role of molecular positions: away from the cavity midplane, even modes can also contribute to the in-plane interaction and produce additional resonances near their cutoffs. For this off-midplane configuration, the RET rate is evaluated using the full interaction tensor in Eq.~\eqref{eq:averaged_rate}, including the mixed in-plane/out-of-plane components.

\section{Small- and Large-Cavity Limits}
\begin{figure}[t]
\centering
\includegraphics[width=1.0\linewidth]{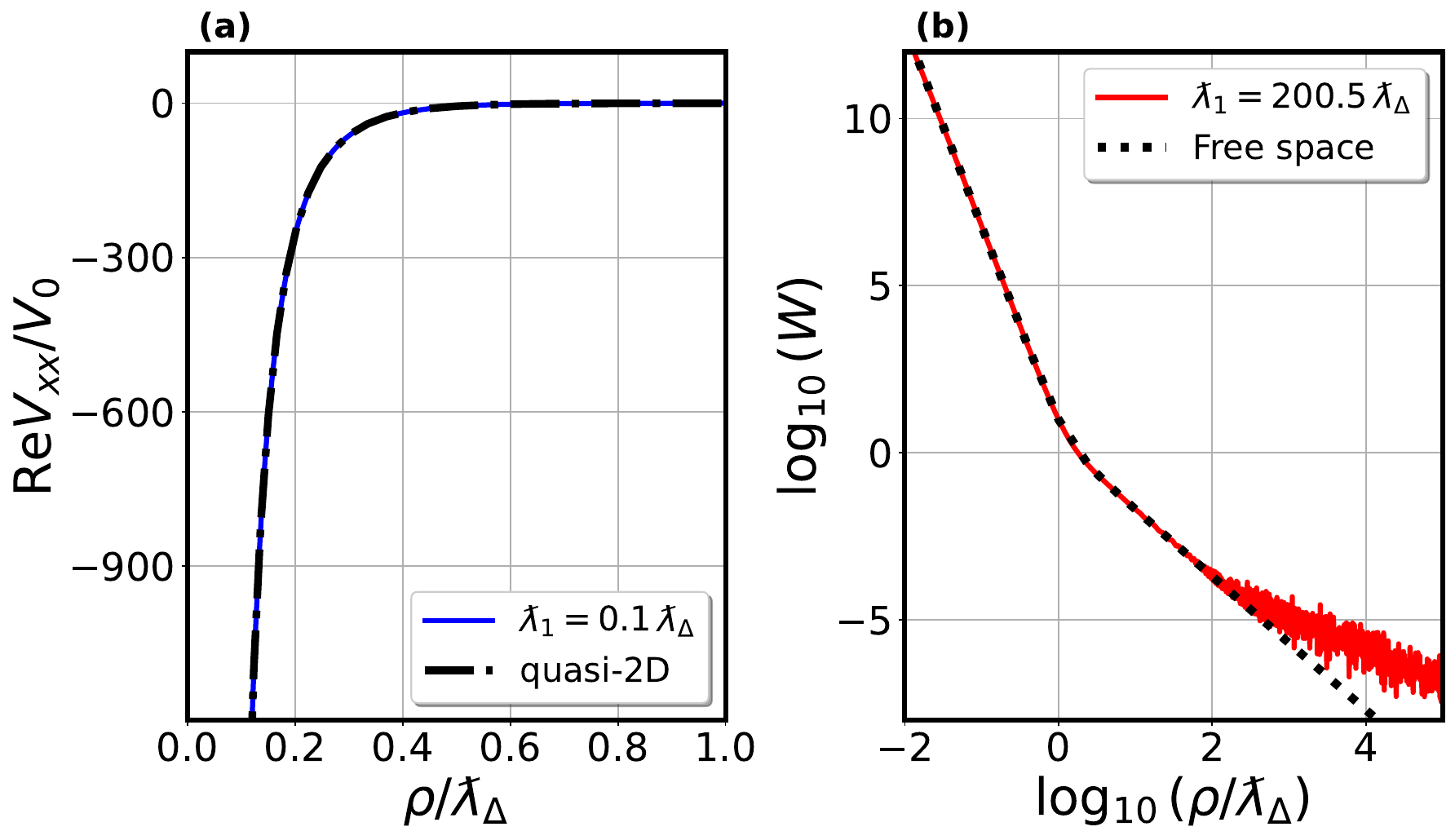}
\caption{(a) Real part of $V_{xx}/V_0$ versus $\rho/\lambdabar_\Delta$ at the cavity midplane for $\Lone=0.1\lambdabar_\Delta$: numerical evaluation of the full cavity mode sum (blue) and quasi-2D electrostatic approximation [Eq.~\eqref{eq:Vij_small_cavity}, dash-dotted]. (b) RET rate $W$ versus $\rho/\lambdabar_\Delta$ on logarithmic scales for $\Lone=200.5\lambdabar_\Delta$: full cavity result (red) and free-space rate $W_{\rm free}$ [Eq.~\eqref{eq:W_free}, dotted].}
\label{fig:extreme_cavity_sizes}
\end{figure}

We finally examine the limiting cases of strong cavity confinement and the recovery of the 3D free-space interaction, as illustrated in Fig.~\ref{fig:extreme_cavity_sizes}. In the small-cavity limit $\Lone\ll\lambdabar_\Delta$, all modes with $p\geq1$ are evanescent with $\chi_p\simeq\lambdabar_p(L)/\lambdabar_\Delta\ll1$ and $\LDgen{p}\simeq\lambdabar_p(L)$. Retaining the leading terms in Eq.~\eqref{eq:Vij}, the in-plane interaction ($i,j=x,y$) reduces to
\begin{align}
V_{ij}&\approx-\frac{4V_0\lambdabar_\Delta^3}{\pi\Lone}\sum_{p=1}^\infty W_{ij}^{(p)}(z_1,z_2)\partial_{\rho_i}\partial_{\rho_j}K_0\left(\frac{\rho}{\lambdabar_p(L)}\right).
\label{eq:Vij_small_cavity}
\end{align}
This expression reproduces the in-plane components of the classical electrostatic dipole--dipole interaction between parallel conducting plates, obtained from the corresponding Green function~\cite{schwinger2019classical}. Figure~\ref{fig:extreme_cavity_sizes}(a) confirms the agreement with the full cavity mode sum for $\Lone=0.1\lambdabar_\Delta$, including the crossover between the near-field and exponentially screened regimes discussed in Sec.~III.

%\begin{figure}[t]
%\centering
%\includegraphics[width=1.0\linewidth]{Figure3_SM.pdf}
%\caption{(a) Real part of $V_{xx}/V_0$ versus $\rho/\lambdabar_\Delta$ at the cavity midplane for $\Lone=0.1\lambdabar_\Delta$: numerical evaluation of the full cavity mode sum (blue) and quasi-2D electrostatic approximation [Eq.~\eqref{eq:Vij_small_cavity}, dash-dotted]. (b) RET rate $W$ versus $\rho/\lambdabar_\Delta$ on logarithmic scales for $\Lone=200.5\lambdabar_\Delta$: full cavity result (red) and free-space rate $W_{\rm free}$ [Eq.~\eqref{eq:W_free}, dotted].}
%\label{fig:extreme_cavity_sizes}
%\end{figure}

In the opposite limit, $L\gg\max(\rho,\lambdabar_\Delta)$, the discrete sum over longitudinal cavity modes approaches an integral, recovering the full retarded dipole--dipole interaction in 3D free space. For $\vec{\rho}=\rho\hat{e}_x$, the interaction tensor reads
\begin{align}
\frac{V_{ab}}{V_0}&\approx e^{{\rm i}\rho/\lambdabar_\Delta}\Bigg[\left(\delta_{ab}-3\rho_{a}\rho_{b}\right)\left(\frac{\lambdabar_\Delta^3}{\rho^3}-{\rm i}\frac{\lambdabar_\Delta^2}{\rho^2}\right)\nonumber\\
&\qquad-\left(\delta_{ab}-\rho_{a}\rho_{b}\right)\frac{\lambdabar_\Delta}{\rho}\Bigg],\qquad (a,b=x,y,z),
\label{eq:V_free_tensor}
\end{align}
with $\rho_{z}=0$. Substituting this expression into Eq.~\eqref{eq:W_diagonal} recovers the free-space RET rate $W_{\rm free}$ of Eq.~\eqref{eq:W_free}. As illustrated in Fig.~\ref{fig:extreme_cavity_sizes}(b) for $\Lone=200.5\lambdabar_\Delta$, the exact cavity result approaches this limit for $\rho\ll L$, while deviations emerge when the intermolecular separation becomes comparable to the cavity length.

\bibliography{biblio_RET_PRL}